\documentclass[twocolumn,aps,pra,10pt,showpacs,floatfix]{revtex4-2}

\usepackage{amsfonts,amsmath,amssymb,bm}
\usepackage{graphicx,verbatim,hyperref}
\usepackage[frak=esstix,scr=boondoxo,cal=dutchcal]{mathalfa}

\usepackage{natbib}
\setcitestyle{authoryear,round,citesep={;}}
\makeatletter\let\NAT@sort\z@\makeatother
\def\ssperp{{\scriptscriptstyle\perp}}
\def\sspar{{\scriptscriptstyle\parallel}}
\def\sun{\odot}
\def\atan{\text{atan}}

\begin{document}

\numberwithin{equation}{section}
\renewcommand{\thesection}{\arabic{section}}
\renewcommand{\thesubsection}{\arabic{section}.\arabic{subsection}}
\makeatletter\renewcommand{\p@subsection}{}\renewcommand{\p@subsubsection}{}\makeatother
\sloppy

\title{The Coronal Equilibrium of Slender Embedded Current-Carrying Fields}
\author{Laurence J. November}
\affiliation{La Luz Physics, La Luz NM 88337-0217 USA\\
{\tt laluzphys@yahoo.com}}
\date{December 10, 2026}

\begin{abstract}\noindent
The equilibrium of a slender non-force-free current-carrying magnetic field superposed on
a coherent background field is studied, separating the comprehensive MHD momentum equation
into independent global background and local embedded field relations.  The global
relation reproduces the original MHD equation without the embedded field but with the
constraint that an ambient atmosphere is required with a gas pressure coupled to the
background magnetic pressure, the same as the minimum embedded-field coronal atmosphere
found in this work by direct pressure balance. The local relation in the most significant
perturbative order of the embedded to background field scales takes the form of the Grad
Shafranov (GS) equation, which describes the static pressure balance of a symmetric
magnetic field. The principal local relation must be static for the scaling of the forcing
terms and the embedded field symmetric for internal-structure invariance along its length
in its equilibrium background field superposition. GS solutions for astrophysical
conditions exhibit the basic 2D arrangements of a current sheet, an azimuthally constant
`simply twisted' cylindrical flux tube, and a flux tube with a periodic azimuthal
tessellation in its outer annulus, which resembles a sunspot penumbra. Field-aligned
perturbed Lorentz forces are possible with 3D background field variations, which, along
with perturbed gas pressure gradients, can drive steady internal embedded field flows even
to Alfv{\'e}n speeds acting over a magnetic field scale height. Solutions are compared
with solar observations of slender flux tubes and prominences.
\end{abstract}
\maketitle

\section{Introduction}
\label{s:intro}

This work identifies the superposition of two geometric extremes of magnetic field
equilibrium as itself a separate composite equilibrium:\ a global coherent field with
local slender non-force-free current-carrying fields embedded within it.  The global and
local fields are noninteracting and free to assume independent equilibrium forms intrinsic
to their geometries and boundary conditions except for essential constraints between them:
Local slender current-carrying fields must always run parallel to the lines of the
undeviating background field, while the outer global background becomes conditioned by a
minimum gaseous coronal atmosphere.

\citet{ParkerEN1972} shows that to satisfy the basic static gas-magnetic equilibrium, any
pattern of relatively weak superposed inhomogeneous magnetic structure must remain
invariant along the lines of a uniform background field.  The problem is reposed in
Section 3 of the first paper in this series \citep[hereafter Ncor1]{November2026a_Ncor1},
where it is similarly shown that an arbitrary current-carrying field retains its
equilibrium in superposition with a uniform background field only if it is invariant in
structure along, running overall parallel to, or embedded within background field lines.
Both arguments suggest that magnetic field structure invariance is applicable even in a
slowly changing background field at least within the small order of the embedded to
background field scales.

With structure invariance along the lines of a relatively large-scale background field,
the cross-sectional arrangements of the independent current-carrying longitudinal and
transverse fields must be separately preserved, which makes the current-carrying field
{\it symmetric}. Transverse-longitudinal symmetry is widely believed to be a prerequisite
for magnetic field stability (\citealt{Grad1967, Grad1985, Edenstrasser1980a,
Freidberg1987}; Section 3.2 in \citealt{Biskamp1993}). Nonsymmetric effects are sometimes
seen in analytic or numerical equilibria, but numerical simulations suggest that these
arrangements tend to destablize and may lead to spontaneous reconnection events
(\citealt{Riyopoulos+Bondeson+Montgomery1982}). In Section \ref{s:Bsym} of this paper the
relationship between transverse-longitudinal magnetic field symmetry and 3D longitudinal
structure invariance is clarified, and the current-carrying field is taken to be symmetric
with the relatively large-scale slowly changing background field defining its degenerate
basis direction.

With the embedded field, e.g.\ flux tube, necessarily following the lines of the
background field but also having a stronger total internal field, it requires a minimum
surrounding ambient atmosphere with the embedded field at the limit of total internal
evacuation. With its internal field producing a gas pressure difference with its
surroundings, the embedded field is non force free, but footpoint motions in the dense
photosphere and convection zone below can specifically maintain individual embedded flux
tubes as non force free. This is unlike the globally determined background field, which is
affected by many uncorrelated photospheric sources and so can more easily relax toward a
force-free state. Slender evacuated filaments are widely in evidence in the solar corona
(\citealt{November+Koutchmy1996_NK96}, hereafter NK96; see short historical review Section
2 of Ncor1).

Different equilibrium non-force-free magnetic field configurations studied in the
scientific literature give separated atmospheres \citep{Dungey1953a, Menzel+Doherty1963,
Pneuman+KoppRA1971a, Comfort+++1979, LowBC1980a, Zweibel+Hundhausen1982}.  A strategy for
the separation of the MHD momentum equation based upon an isotropic gas pressure into a
local relation for a slender symmetric non-force-free current-carrying field and a global
relation for the coherent background field is developed in Section \ref{s:MHs} following
the methodology of \citet[hereafter N04]{November2004_N04}.  The separated global relation
is the same as the MHD equation without the embedded field but augmented by an ambient
atmosphere of gas pressure $P_{\rm{c}}$ determined solely by the strength of the
background field ${\bf{B}}_{\rm{c}}$,
\begin{equation}
P_{\rm{c}}=\beta_{\rm{c}}\frac{{\bf{B}}_{\rm{c}}^2}{8\pi},
\label{e:PB}
\end{equation}
which is the same as the minimum atmosphere surrounding slender non-force-free evacuated
embedded fields required by direct pressure balance derived in this previous work (NK96;
N04; Section 4 of Ncor1).  The coupling coefficient $\beta_{\rm{c}}$ is a single constant
fixed by the overall strongest non-force-free embedded current-carrying fields throughout
the large-scale magnetically connected coronal atmosphere.

Unlike usual nonmagnetic atmospheres where the temperature controls the radial gas
pressure stratification, the background field in the minimum-atmosphere coupled
equilibrium of Eq.\ (\ref{e:PB}) defines the ambient gas pressure and so its scale height,
and then the ambient gas pressure scale height fixes the temperature following the radial
hydrostatic force balance.  As discussed in Ncor1, processes naturally move and heat the
gas acting to maintain the equilibrium stratification.  Along with the temperature, the
gas pressure distribution gives the density throughout the coronal atmosphere and
refilling flow stream profiles in steady conditions. The temperature and steady flow
speeds are defined using only the local mean particle mass of the gas, gravitational
acceleration, and scale height of the background field, whereas the gas pressure and
density profiles scale with the coupling coefficient $\beta_{\rm{c}}$ and overall strength
of the global background field too. Static and steady minimum atmospheres have
temperatures, densities, and outflows in accord with what can be inferred for the extended
atmospheres around all sizes of astrophysical bodies, around the sun, stars, planets,
neutron stars, black holes, and outside the galactic central bulge, as this series of
papers elaborates.

This paper explores the local relation for the embedded field in detail in Section
\ref{s:local} and thereafter.  In usual astrophysical highly conductive conditions,
magnetic fields are frozen into the fluid with flows running everywhere parallel to field
lines, and strong transverse magnetically produced forces must be balanced by gas pressure
gradients (cf.\ Appendix of Ncor1; \citealt{Grad+Rubin1958}; \S70 and \S71
\citealt{Landau+Lifshitz-v8}; \citealt{Priest1985}).  Thus the local relation has to be
based upon the static balance of gas and embedded-field Lorentz forces, and in a symmetric
embedded field becomes the well-studied Grad Shafranov (GS) equation in the principal
perturbative order of the embedded field thickness to background field scale height. The
GS equation has exact 2D equilibria in certain geometries relevant to astrophysical
fields, Cartesian and cylindrical, with their longitudinal coordinate the degenerate
direction or invariant basis vector along the background field, as developed in Section
\ref{s:GS}. The toroidal tokomac axisymmetric geometry considered for laboratory plasmas
has its azimuthal cylindrical as its invariant GS basis vector.

Residual forces are left in the local embedded field relation of less-significant
perturbative order, which lead to Lorentz force terms that can be longitudinal and drive
flows within embedded fields.  Though overall Lorentz forces always have to point
perpendicular to field lines, a perturbed Lorentz force can exert a component along them.
Embedded field perturbative effects seen in coronal flux tubes are compared with
observations of solar prominences in Section \ref{s:prom}.

An isotropic gas pressure needed for the embedded field equilibrium developed here might
seem most applicable to denser inner coronae as around the sun, stars, planets, and
collapsed objects, but it can be appropriate too further out or in very low density
interstellar or intergalactic conditions where it appears that flux tubes are still
present. In denser conditions, collisional mixing like Coulomb scattering naturally
produces gas pressure isotropy. Charged-particle Larmor precession is regarded as an
effective transverse mixing mechanism that gives a two-component gas pressure in the very
low density photoionized galactic and extragalactic environments
\citep{ChewGF+Goldberger+LowFE1956}. Transverse mixing alone is sufficient to obtain a
coupling between the transverse gas and magnetic pressures, since the coupling constraint
Eq.\ (\ref{e:PB}) comes from the transverse pressure balance.

Anyway, even where particle mean free paths are relatively large, various processes are
still known to be able to affect an isotropic gas pressure relevant for collisionless MHD
(see \citealt{Freidberg1987}). Radiative effects and charged-particle Larmor precession in
the presence of magnetic field waves or instabilities can mix a collisionless gas in 3D.
Equilibrium gas pressure depletions with transverse field-line fluctuations along flux
tubes and coupled longitudinally traveling shear Alfv{\'e}n waves can mix and isotropize a
collisionless gas too turbulently in 3D on scales as small as magnetic field
inhomogeneities.

\section{Field Symmetry in 3D}
\label{s:Bsym}

The three-element symmetric magnetic field vector $\bar{\bf{B}}$ with the solenoidal
continuity constraint ${\bm\nabla}{\bm\cdot}\bar{\bf{B}}=0$ can be written in the
form
\begin{equation}
\bar{\bf{B}}=\Big\{{\bm\nabla}{\bm\times}\alpha{\bm\Omega}\Big\}_{\ssperp}+
\Big\{\check{b}{\bm\Omega}\Big\}_{\sspar},
\label{e:Bsym}
\end{equation}
determined by two variables with the transverse field
$\bar{\bf{B}}_{\ssperp}=\{\}_{\ssperp}$ based upon a scalar flux function $\alpha$, and
the longitudinal field $\bar{\bf{B}}_{\sspar}=\{\}_{\sspar}$ upon a scalar field function
$\check{b}$ symmetric along a basis vector ${\bm\Omega}$. With
${\bm\nabla}{\bm\cdot}\bar{\bf{B}}=0$, the longitudinal field function must be constant
along basis vector lines
\begin{equation}
{\bm\nabla}{\bm\cdot}(\check{b}{\bm\Omega})=0,\ \ \text{or}\quad
{\bm\Omega}{\bm\cdot}{\bm\nabla}\check{b}=0.
\label{e:divb}
\end{equation}
taking the basis vector ${\bm\Omega}$ to be solenoidal
${\bm\nabla}{\bm\cdot}{\bm\Omega}=0$, like the background field.

A nonsymmetric field is fully represented by two scalars too like in the transverse field
of Eq.\ (\ref{e:Bsym}) but instead with the longitudinal field written
$\{\}_{\sspar}\rightarrow{\bm\nabla}{\bm\times}({\bm\nabla}{\bm\times}b{\bm\Omega})$, and
with neither the nonsymmetric $\alpha$ or $b$ needing to satisfy continuity constraints
like Eq.\ (\ref{e:divb}). A total field ${\bf{B}}=\bar{\bf{B}}+\acute{\bf{B}}$ including a
weak superposed separately solenoidal nonsymmetric field $\acute{\bf{B}}$ written in terms
of its three vector elements is considered in the development of the local equilibrium
solutions given in Section \ref{s:local}.

In the definition given in Eq.\ (\ref{e:Bsym}), the basis vector ${\bm\Omega}$ specifies a
direction of magnetic structure invariance. It is usual to suppose ${\bm\Omega}$ to be a
straight axis ${\bm\Omega}={\bm\nabla}z$ as in Cartesian $(x,y,z)$ or cylindrical
$(r,\phi,z)$ magnetic field geometries, or even the azimuthal cylindrical axisymmetric
${\bm\Omega}={\bm\nabla}\phi$, as a magnetic field constant in $\phi$ but varying in $r$
as for the tokomac toroidal geometry or solar flux tube models described in Section
\ref{ss:models} below. If the basis vector ${\bm\Omega}$ is potential with
${\bm\nabla}{\bm\times}{\bm\Omega}=0$ as all coordinate designations, then the transverse
field reduces to the Clebsch magnetic-flux coordinate form
${\bm\nabla}{\bm\times}\alpha{\bm\Omega}={\bm\nabla}\alpha{\bm\times}{\bm\Omega}+\alpha{\bm\nabla}{\bm\times}{\bm\Omega}={\bm\nabla}\alpha{\bm\times}{\bm\Omega}$,
but nonpotential basis vectors are of interest in this work.

For the necessary invariance along background field lines, the basis vector takes on a
broadened meaning as a dimensionless {\it universal coordinate} that must follow the
slowly changing arbitrarily curved background field
\begin{equation}
{\bm\Omega}=\frac{{\bf{B}}_{\rm{c}}}{\check{b}_{\rm{c}}}.
\label{e:Bcpar}
\end{equation}
The coefficient $\check{b}_{\rm{c}}$ is the asymptotic longitudinal field function
$\check{b}$ outside the slender embedded field, which may be divided from its interior
value over a tangential discontinuity. With the longitudinal field function $\check{b}$
constant along ${\bm\Omega}$ by Eq.\ (\ref{e:divb}), the asymptotic $\check{b}_{\rm{c}}$
must be a global constant. The asymptotic transverse flux function must vanish
$\alpha\rightarrow0$ for consistency in a nonpotential basis vector, and so the
corresponding transverse field function defined below $\check{a}\rightarrow0$. With the
basis vector in Eq.\ (\ref{e:Bcpar}), the magnetic field in Eq.\ (\ref{e:Bsym}) always
gives back the background field $\bar{\bf{B}}$ away from the embedded field center,
$\bar{\bf{B}}\rightarrow{\bf{B}}_{\rm{c}}$ as it has too.

With the arguments of \citet{ParkerEN1972} and Section 3 of Ncor1 showing that the
embedded field must be being faithfully mapped to follow background field lines at least
to within the small relative order of the embedded to background field scales, the
detailed internal cross-sectional structure of the embedded field has to be uniformly
mapped as its dimension $r_{\rm{f}}$, the thin current sheet half thickness or slender
flux tube radius, slowly varies along changing basis-vector ${\bm\Omega}$ or
background-field lines. The longitudinal field cross-sectional structure is automatically
invariant with its flux conserved in the symmetric field definition of Eq.\ (\ref{e:Bsym})
with the independent longitudinal field $\check{b}{\bm\Omega}$ and basis vector
${\bm\Omega}$ continuities in Eq.\ (\ref{e:divb}). These give a longitudinal field
function $\check{b}$ specifying the embedded-field cross-sectional fine structure that
remains constant all along basis vector ${\bm\Omega}$ lines.

On the other hand, a transverse field component is defined by a {\it derivative} of
$\alpha$ perpendicular to ${\bm\Omega}$ taken out of the full transverse field
${\bm\nabla}\alpha{\bm\times}{\bm\Omega}$ in a potential basis vector.  For internal
structure invariance along a given basis vector line, any transverse field derivative must
simply scale down (or up) changing amplitude proportionally as ${\bm\Omega}$ uniformly
spreads (or shrinks) or the embedded-field characteristic spatial scale $r_{\rm{f}}$
increases (or decreases). Thus the flux function $\alpha$ has to change in proportion to
$r_{\rm{f}}$ for flux conservation, giving a transverse field function defined
$\check{a}=\alpha/r_{\rm{f}}$ that remains constant along any given basis vector line with
the representative transverse field $\alpha{\bm\Omega}/r_{\rm{f}}$ and basis vector
${\bm\Omega}$ separately conserved
\begin{equation}
{\bm\nabla}{\bm\cdot}\left(\frac{\alpha{\bm\Omega}}{r_{\rm{f}}}\right)
={\bm\nabla}{\bm\cdot}\left(\check{a}{\bm\Omega}\right)=0,\ \ \text{or}\quad
{\bm\Omega}{\bm\cdot}{\bm\nabla}\check{a}=0,
\label{e:diva}
\end{equation}
strictly in a potential basis vector. The embedded-field characteristic scale $r_{\rm{f}}$
plays a special role in the definition of the transverse field, acting to properly
normalize its cross-sectional coordinates so that they give a faithful magnetic field
mapping all along changing basis vector lines.  Small deviations due to slow variations in
the rate of basis vector change over the embedded-field cross section are taken into
account by allowing a limited cross-sectional variation in $r_{\rm{f}}$ as described with
the explicit implementations given in Section \ref{s:GS} and Appendix \ref{a:BF1} below.

The representative transverse field $\alpha{\bm\Omega}/r_{\rm{f}}$ is not parallel to the
transverse field ${\bm\nabla}\alpha{\bm\times}{\bm\Omega}$, but a linear combination of
the $\alpha{\bm\Omega}/r_{\rm{f}}$ elements has to give back the vector
${\bm\nabla}\alpha{\bm\times}{\bm\Omega}$ on any given basis vector line. The divergence
${\bm\nabla}{\bm\cdot}$ of the transverse field,
${\bm\nabla}\alpha{\bm\times}{\bm\Omega}={\bm\nabla}{\bm\times}\alpha{\bm\Omega}$ in a
potential basis vector, is automatically zero by the divergence identity, whereas the
divergence ${\bm\nabla}{\bm\cdot}$ of the representative transverse field
$\alpha{\bm\Omega}/r_{\rm{f}}$ is zero with the transverse field maintaining structure
invariance and continuity along basis vector lines. A basis vector winding in azimuth
around a flux tube is also possible in one of the equilibrium solutions of interest, but
does not lead to a rescaling of the spatial derivatives.

The constancy of the parts of the symmetric field along ${\bm\Omega}$ given by the zero
directional derivatives ${\bm\Omega}{\bm\cdot}{\bm\nabla}=0$ in Eqs.\ (\ref{e:divb}) and
(\ref{e:diva}) is a generalization of the vanishing derivative in the degenerate axis
(say) ${\bm\nabla}z$ commonly used to define the longitudinal basis vector ${\bm\Omega}$
in pure 2D equilibria, $\partial\check{b}/\partial z=\partial\check{a}/\partial
z=\partial\alpha/\partial z=0$, with $\alpha=r_{\rm{f}}\check{a}$, since restricted to
exactly 2D conditions $r_{\rm{f}}$ stays constant along ${\bm\Omega}$ or ${\bm\nabla}z$.

In a nonpotential basis vector, small deviations arise in the continuity relation Eq.\
(\ref{e:diva}) and the transverse field $\bar{\bf{B}}_{\ssperp}$ in Eq.\ (\ref{e:Bsym})
shows small departures from perpendicular to the longitudinal $\bar{\bf{B}}_{\sspar}$.
Still the transverse field in Eq.\ (\ref{e:Bsym}),
$\bar{\bf{B}}_{\ssperp}={\bm\nabla}{\bm\times}\alpha{\bm\Omega}$, is the natural
arrangement for the 3D symmetric field even in a nonpotential basis vector as being zero
under the divergence operator makes the total field $\bar{\bf{B}}$ solenoidal with the
structure invariance and flux conservation of the longitudinal field
$\check{b}{\bm\Omega}$ along basis vector lines expressed in Eq.\ (\ref{e:divb}).
Deviations do not affect the principal-order embedded field equilibrium, but get taken up
unconstrainedly by less-significant higher-order perturbations as elaborated below. With
this symmetric field definition, the embedded field always runs everywhere parallel to
background field lines but with small internal effects of higher perturbative order
introduced along its length in a nonpotential or even just slowly changing background
field.

There are consequences to having the basis vector ${\bm\Omega}$ slowly spatially varying
in amplitude as in Eq.\ (\ref{e:Bcpar}) unlike a unit-vector spatial coordinate like
${\bm\Omega}={\bm\nabla}z$. With the derivatives of the basis vector ${\bm\Omega}$
relatively small, the Lorentz force
${\bf{L}}=({\bm\nabla}{\bm\times}\bar{\bf{B}}){\bm\times}\bar{\bf{B}}/(4\pi)$ with
$\bar{\bf{B}}$ from Eq.\ (\ref{e:Bsym}) scales in amplitude like the squared basis vector
${\bm\Omega}^2$.  The corrected Lorentz force ${\bf{L}}/{\bm\Omega}^2$ gives a definition
for $\check{\bf{L}}$ described below that leads to a proper GS relation in principal order
along the embedded field length, like what is normally obtained with the basis vector a
coordinate as ${\bm\Omega}={\bm\nabla}z$.  The factoring of the squared basis vector out
of the Lorentz force provides a natural framework for the separation of the momentum
equation into globally and locally varying parts as elaborated in the next Section
\ref{s:MHs}. Physical parameters particular to a proper local equilibrium as
$\check{\bf{L}}$ or the field functions $\check{a}$ and $\check{b}$ are called interior
functions of the embedded field and are distinguished by an overcheck symbol.

\begin{figure}[htbp!]
\centering\noindent
\centerline{\includegraphics[width=0.75\columnwidth]{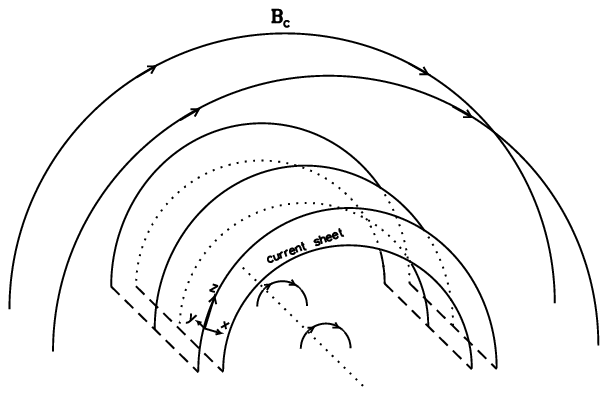}}
\caption{Current sheet embedded in an arcade magnetic field.}
\label{f:arcade}
\end{figure}

\begin{figure}[htbp!]
\centering\noindent
\centerline{\includegraphics[width=0.75\columnwidth]{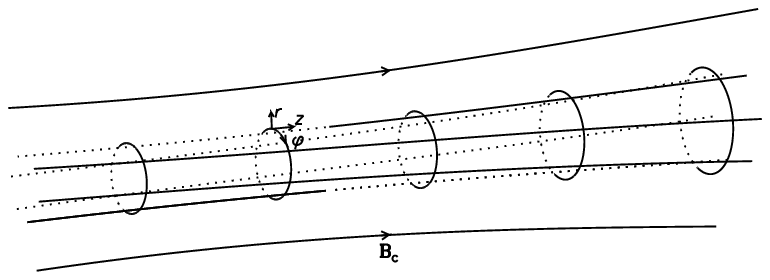}}
\caption{Flux tube in a slowly expanding and helically winding background field.}
\label{f:fluxtube}
\end{figure}

Some example field geometries are illustrated with local coordinates labeled: a current
sheet running parallel to or embedded within a magnetic arcade in Figure \ref{f:arcade},
and a flux tube embedded within a slowly changing background field in Figure
\ref{f:fluxtube}.  The $z$ axis runs parallel to the embedded-field central basis vector
within every locale. The basis vector or background field can be expanding, contracting,
or winding.

An azimuthally pointed transverse flux tube field
${\bm\nabla}{\bm\times}\alpha{\bm\Omega}$ due to a radially varying $\alpha[r]$ is
commonly called a field {\it twist}, which is strictly mathematically distinct from a
background field {\it helical winding}.  A winding indicates a nonpotential basis vector
or background field, ${\bm\nabla}{\bm\times}{\bm\Omega}$ nonzero, and might be produced in
different ways as by large-scale photospheric shearing motions straddling a neutral line
like is thought to be important in the formation of prominences
\citep{van_Ballegooijen+Martens1990}. Effects that might be associated with an embedded
field twist, as a field line current or internal Lorentz force may result from a
background field winding, but with the scale of the background field relatively large,
these are rendered to less-significant higher perturbative order in the local embedded
field relation.  The background field helical winding is developed in Appendix \ref{a:BF1}
and considered with the example solutions presented in Section \ref{s:GS}.

\section{Global-Local Equation Separation}
\label{s:MHs}

For the demonstration of a global-local separation, an MHD momentum equation is adopted
based upon an isotropic gas pressure, written explicitly here with flow, gravitational,
and Lorentz forces
\begin{equation}
{\bm\nabla}P+\rho\frac{D{\bf{u}}}{Dt}+\rho g{\bm\nabla}R=
\frac{1}{4\pi}({\bm\nabla}{\bm\times}{\bf{B}}){\bm\times}{\bf{B}}\equiv{\bf{L}},
\label{e:MHs}
\end{equation}
for the scalar gas pressure $P$, density $\rho$, flow field ${\bf{u}}$, downward
gravitational acceleration $g[R]$, magnetic field ${\bf{B}}$ in Gaussian cgs units, and
including the total time derivative to allow a time-varying flow field
$D{\bf{u}}/Dt=\partial{\bf{u}}/\partial{t}+{\bf{u}}{\bm\cdot}{\bm\nabla}{\bf{u}}$ for
assessment of near equilibrium effects.  Many other physical processes are of interest and
might be straightforwardly included in the separation procedure described here.

The system of MHD equations is completed with the auxiliary mass continuity equation and
magnetic induction relation for fully conductive conditions of zero magnetic diffusivity
usual for astrophysical plasmas
\begin{equation}
\frac{\partial\rho}{\partial t}+{\bm\nabla}{\bm\cdot}(\rho{\bf{u}})=0,\quad
\frac{\partial{\bf{B}}}{\partial t}-{\bm\nabla}{\bm\times}\left({\bf{u}}{\bm\times}{\bf{B}}\right)=0.
\label{e:cont}
\end{equation}
Neither auxiliary relation actually explicitly enters into the formulation given in this
paper as possible flow solutions are only outlined in reference to gas-pressure-gradient
and Lorentz forces. It is usual to drop the density time derivative in the continuity
equation applying the Boussinesq approximation, which excludes waves, and the magnetic
field might be assumed to be constant in near equilibrium solutions.  Where magnetic field
evolution is relatively slow, the induction relation gives fields always frozen into the
fluid, that is with flows following magnetic field lines ${\bf{u}}\parallel{\bf{B}}$.
Upper case coordinates $(R,\Theta,\Phi)$ are used for the global spherical, e.g.\ helio-,
stellar-, planetary-, or galactic-centered system, whereas lower-case are reserved for the
embedded field. Square braces are used throughout to denote a functional dependence to
clearly distinguish the complicated functional relations that arise.

\subsection{Separable Arrangement}
\label{ss:MHs}

The total Lorentz force from the right side of the force-balance Eq.\ (\ref{e:MHs}) is
separated into global and local parts ${\bf{L}}={\bf{L}}_{\rm{c}}+{\bf{L}}_{\rm{f}}$, and
the equation grouped with the globally varying terms written on the left side and the
locally varying terms on the right
\begin{equation}
{\bm\nabla}P+\left\{\frac{mP}{kT_{\rm{c}}}\frac{D{\bf{u}}_{\rm{c}}}{Dt}
+\frac{mgP}{kT_{\rm{c}}}{\bm\nabla}R-{\bf{L}}_{\rm{c}}\right\}
={\bf{L}}_{\rm{f}}-{\bf{F}}_{\rm{f}},
\label{e:MHs2}
\end{equation}
keeping the full globally and locally varying gas pressure $P$ on the left side, with the
density $\rho$ eliminated in favor of the gas pressure $P$ and temperature $T$ using the
ideal-gas law $\rho=mP/(kT)$ for $m$ the mean particle mass and $k$ Boltzmann's constant.
The locally varying terms subscripted `f' all go to zero away from the embedded field
whereas the globally varying terms `c' do not.  The local Lorentz force
${\bf{L}}_{\rm{f}}$ includes overlapping effects due to the presence of the background
field within the embedded field locale, unlike the Lorentz force ${\bf{L}}_{\mathcal{f}}$
defined in Section 3 of Ncor1, which is for the embedded field offset alone without the
background field.

The arrangement of Eq.\ (\ref{e:MHs2}) is like that used in Green's function analysis with
the local driving term for the particular solution written on the right side. The meaning
might seem qualitatively similar too, as forces local to the embedded field act as a kind
of generator for the global equilibrium atmosphere everywhere outside them.

Some algebraic separation of the terms is needed to divide the purely globally varying
parts from their locally varying remainders.  A velocity field particular to the embedded
field, denoted ${\bf{u}}_{\rm{f}}$, might be taken to superpose with the ambient velocity
${\bf{u}}_{\rm{c}}$ to give the total ${\bf{u}}={\bf{u}}_{\rm{c}}+{\bf{u}}_{\rm{f}}$, but
in practice, embedded field flows can be reasonably expected to be spatially distinct
from, and nowhere actually overlapping with external ambient flows ${\bf{u}}_{\rm{c}}$, so
that within the embedded field the total velocity may be simply expressed as
${\bf{u}}={\bf{u}}_{\rm{f}}$ and outside ${\bf{u}}={\bf{u}}_{\rm{c}}$.  The temperature
within the current-carrying field $T$ contains the globally varying part $T_{\rm{c}}$,
which separates out from the locally varying part in Eq.\ (\ref{e:MHs2}). A density
difference caused by a temperature at variance to the local ambient gives a thermally
produced buoyancy within the current-carrying field, which adds to the independent
internal local steady flow ${\bf{u}}_{\rm{f}}$ to give the local residual force
\begin{equation}\begin{split}
{\bf{F}}_{\rm{f}}&=\frac{Pm}{kT}\frac{D{\bf{u}}_{\rm{f}}}{Dt}
+mgP\left(\frac{1}{kT}-\frac{1}{kT_{\rm{c}}}\right){\bm\nabla}R\\
&\quad\quad\quad-\mu\left({\bm\nabla}^2{\bf{u}}_{\rm{f}}-{\bm\nabla}({\bm\nabla}{\bm\cdot}{\bf{u}}_{\rm{f}})\right).
\label{e:FFf0}
\end{split}\end{equation}
Local dissipative effects are included in the last term with $\mu$ the coefficient of
viscosity. Internal flows ${\bf{u}}_{\rm{f}}$ and temperature differences with the ambient
$T-T_{\rm{c}}$ both die off away from the embedded field as $T\rightarrow T_{\rm{c}}$.

\subsection{Equation Template with Integrating-Factor}
\label{ss:MHssep}

An arbitrary superposition of global forces even in addition to those explicitly included
in the MHD momentum Eq.\ (\ref{e:MHs2}) can be encorporated into a single scalar
integrating factor $\Psi$ with the substitution
\begin{equation}
P=\check{P}\exp[-\Psi],
\label{e:ifac0}
\end{equation}
as taking the gradient leads to the equation
\begin{equation}
{\bm\nabla}P+\left\{P{\bm\nabla}\Psi\right\}=\exp[-\Psi]{\bm\nabla}\check{P},
\label{e:ifac1}
\end{equation}
which can be seen to be a perfect template for the gas pressure gradient, curly bracket,
and right side of the MHD Eq.\ (\ref{e:MHs2}) in its respective terms. A scalar
integrating factor $\Psi$ rather than a tensor is justified by the assumption of pressure
isotropy, which necessitates that both $P$ and $\check{P}$ be scalar quantities in Eq.\
(\ref{e:ifac0}).

Laying the template Eq.\ (\ref{e:ifac1}) over the MHD Eq.\ (\ref{e:MHs2}) gives the
pressure relation from the equated right sides
\begin{equation}
\exp[-\Psi]{\bm\nabla}\check{P}={\bf{L}}_{\rm{f}}-{\bf{F}}_{\rm{f}},
\label{e:MHs4a}
\end{equation}
and the integrating factor from the equated left-sides
\begin{equation}
{\bm\nabla}\Psi=\frac{m}{kT_{\rm{c}}}\frac{D{\bf{u}}_{\rm{c}}}{Dt}+
\frac{mg}{kT_{\rm{c}}}{\bm\nabla}R-\frac{1}{P}{\bf{L}}_{\rm{c}}.
\label{e:MHs4b}
\end{equation}
The global Lorentz force part, defined
${\bf{L}}_{\rm{c}}=P/(4\pi{P_{\rm{c}}})({\bm\nabla}{\bm\times}{\bf{B}}_{\rm{c}}){\bm\times}{\bf{B}}_{\rm{c}}$,
gives back the Lorentz force asymptotically away from the embedded field where
$P\rightarrow P_{\rm{c}}$.  The leading coefficient $P/P_{\rm{c}}$ keeps the integrating
factor $\Psi$ a purely global function even in the vicinity of the embedded field. The
properties of the global Lorentz force ${\bf{L}}_{\rm{c}}$ are further elaborated below in
Section \ref{ss:Lc}.

\subsection{Separated Relations}
\label{ss:MHs2}

Like what is described in Section \ref{s:Bsym}, the Lorentz force within the embedded
field separates into the product ${\bf{L}}_{\rm{f}}=\check{\bf{L}}{\bm\Omega}^2$, with
$\check{\bf{L}}$ an interior function that properly represents magnetic forces in the
principal-order local embedded field equilibrium.  In the local Lorentz force
${\bf{L}}_{\rm{f}}={\bf{L}}-{\bf{L}}_{\rm{c}}$, the global part ${\bf{L}}_{\rm{c}}$ is of
lesser-significance as it is based upon a derivative of the background field and so does
not contribute to the Lorentz force interior function
$\check{\bf{L}}={\bf{L}}_{\rm{f}}/{\bm\Omega}^2$ in principal order.  Thus Eq.
(\ref{e:MHs4a}) is rearranged
\begin{equation}
\exp[-\Psi]{\bm\nabla}\check{P}=
{\bm\Omega}^2\left(\check{\bf{L}}-\check{\bf{F}}\right).
\label{e:MHs4c}
\end{equation}
With the Lorentz force the dominant internal embedded field force, the residual force
within the parenthetical can be written as an embedded-field interior function too
$\check{\bf{F}}={\bf{F}}_{\rm{f}}/{\bm\Omega}^2$ without affecting the principal-order
local equilibrium.  Weak effects are left from the principal-order Lorentz force interior
function $\check{\bf{L}}$ for the various possible embedded and nearby background field
geometries, which give small deviations of higher perturbative order in the local embedded
field solutions as elaborated below.

In the arrangement of Eq.\ (\ref{e:MHs4c}), the local forces within the parenthetical are
rapidly spatially varying transverse to the embedded field while the integrating factor
$\Psi$ and basis vector ${\bm\Omega}$ are large-scale globally varying 3D functions.  With
their distinct spatial properties, the term separation is suggested
\begin{equation}
\exp[-\Psi]={\bm\Omega}^2,
\label{e:MHs5a}
\end{equation}
for the global scalar factors, and
\begin{equation}
{\bm\nabla}\check{P}=\check{\bf{L}}-\check{\bf{F}},
\label{e:MHs5b}
\end{equation}
for the local vector equilibrium of the embedded field.  Since the local forces are
nonzero only in the locale of the embedded field, the integrating-factor basis-vector
relation Eq.\ (\ref{e:MHs5a}) is directly applicable only in the vicinity of the embedded
field and along its length, but it still controls the globally continuous functions
outside the embedded field and extends consistently to all other embedded fields in their
arbitrary ubiquitous global distribution. The separation constant for Eqs.\
(\ref{e:MHs5a}) and (\ref{e:MHs5b}) is taken to be one as this leads to a consistent
definition for the local pressure variable $\check{P}$ in the GS equilibrium solutions as
discussed at the end of this section and developed in Section \ref{s:local} and
thereafter.

An ambient force relation can be obtained by rearranging the global relation Eq.\
(\ref{e:MHs5a}). Taking the natural log of both sides and operating with the gradient
yields
\begin{equation}
{\bm\nabla}\Psi=-{\bm\nabla}\ln({\bm\Omega}^2),
\nonumber
\end{equation}
and substituting the integrating factor from Eq.\ (\ref{e:MHs4b}),
\begin{equation}
{\bm\nabla}\ln({\bm\Omega}^2)+\frac{m}{kT_{\rm{c}}}\frac{D{\bf{u}}_{\rm{c}}}{Dt}
+\frac{mg}{kT_{\rm{c}}}{\bm\nabla}R=\frac{1}{P}{\bf{L}}_{\rm{c}}.
\label{e:MHs6a}
\end{equation}
A separation constant has no effect in the global relation too as it gets eliminated under
the gradient of the log.  The global relation is indistinguishable from the MHD equation
with the external ambient gas pressure defined by the global proportionality
$P_{\rm{c}}\propto{\bm\Omega}^2\propto{\bf{B}}_{\rm{c}}^2$,
\begin{equation}\begin{split}
&{\bm\nabla}P_{\rm{c}}+\frac{P_{\rm{c}}m}{kT_{\rm{c}}}\frac{D{\bf{u}}_{\rm{c}}}{Dt}
+\frac{P_{\rm{c}}mg}{kT_{\rm{c}}}{\bm\nabla}R=
\frac{1}{4\pi}({\bm\nabla}{\bm\times}{\bf{B}}_{\rm{c}}){\bm\times}{\bf{B}}_{\rm{c}},\\
&\hskip3cm\text{with}\quad
P_{\rm{c}}=\beta_{\rm{c}}\frac{{\bf{B}}_{\rm{c}}^2}{8\pi},
\label{e:MHs6b}
\end{split}\end{equation}
choosing a constant of proportionality for the ambient gas pressure to give the coupling
constraint Eq.\ (\ref{e:PB}) with both $\check{b}_{\rm{c}}^2$ and the coupling coefficient
$\beta_{\rm{c}}$ positive global constants, and then substituting the global Lorentz force
part ${\bf{L}}_{\rm{c}}$. More usually the MHD equation is written in terms of the ambient
density $\rho_{\rm{c}}=P_{\rm{c}}m/(kT_{\rm{c}})$ rather than the temperature
$T_{\rm{c}}$,
\begin{equation}\begin{split}
&{\bm\nabla}P_{\rm{c}}+\rho_{\rm{c}}\frac{D{\bf{u}}_{\rm{c}}}{Dt}+\rho_{\rm{c}}g[R]{\bm\nabla}R=
\frac{1}{4\pi}({\bm\nabla}{\bm\times}{\bf{B}}_{\rm{c}}){\bm\times}{\bf{B}}_{\rm{c}},\\
&\hskip3cm\text{with}\quad
P_{\rm{c}}=\beta_{\rm{c}}\frac{{\bf{B}}_{\rm{c}}^2}{8\pi}.
\label{e:MHs6c}
\end{split}\end{equation}

The separation procedure identifies the squared basis vector ${\bm\Omega}^2$ in Eq.\
(\ref{e:MHs6a}) as proportional to a gas pressure $P_{\rm{c}}$ in order to obtain a viable
MHD equation for the external ambient.  However an added offset to the background gas
pressure is always allowed, but only as long as it is everywhere positive since it has to
give a positive gas pressure $P_{\rm{c}}$ even where ${\bm\Omega}^2$ gets arbitrarily
small, and corresponds anyway to the gas pressure within the embedded field. The coupling
constraint for $P_{\rm{c}}$ thus only gives the {\it minimum} atmosphere for equilibrium
with the embedded field evacuated.  Embedded current-carrying fields can exist in
equilibrium in a background atmosphere with a gas pressure greater than the minimum
atmospheric requirement defined by the coupling constraint of Eqs.\ (\ref{e:MHs6b}) and
(\ref{e:MHs6c}), and then they do not reach total internal evacuation. Embedded fields are
in an atmosphere greater than their minimum requirement below the solar transition region.

Eq.\ (\ref{e:MHs6c}) is the MHD momentum equation for the global ambient but with the
added ambient pressure coupling constraint for $P_{\rm{c}}$ due to internal embedded-field
magnetic forces. The coupling constraint agrees with the minimum atmosphere Eq.\
(\ref{e:PB}) derived using the explicit pressure balance for evacuated flux tubes
presented in the earlier papers with the coupling coefficient $\beta_{\rm{c}}$ determined
by the magnitude of the overall strongest globally distributed non-force-free embedded
fields. The argument here shows that the global equilibrium with the coupling constraint
remains applicable even with a relatively strong transverse field in the embedded field,
and with added effects, which may include flows or Lorentz forces in the background field
like those explicitly included, or possible dissipative effects, cosmic ray or radiation
pressures, etc., which can be straightforwardly put in.

The coupling constraint has to play the dominant role in the MHD force balance of the main
Eq.\ (\ref{e:MHs6c}) perpendicular to field lines. Transverse transport processes like
flows, thermal conductivity, or particle diffusion tend to act slowly compared to
restoration rates for the coupled equilibrium. Where embedded flux tubes are ubiquitous,
they give an atmosphere that is not horizontally gravitationally stratified but follows
the background magnetic field like the global-scale azimuthally inhomogeneous appearance
of the solar corona seen during total eclipses. Variations along field lines are still
determined by the longitudinally projected radial component of the MHD force Eq.\
(\ref{e:MHs6c}).

A physical interpretation for the separated gas pressure $\check{P}$ in Eq.\
(\ref{e:MHs5b}) can be obtained by combining Eq.\ (\ref{e:ifac0}) with (\ref{e:MHs5a})
\begin{equation}
P=\check{P}{\bm\Omega}^2,
\label{e:Pcoup}
\end{equation}
as substituting with ${\bm\Omega}={\bf{B}}_{\rm{c}}/b_{\rm{c}}$ and then for
${\bf{B}}_{\rm{c}}$ using the coupling constraint from Eqs.\ (\ref{e:MHs6b}) or
(\ref{e:MHs6c}) gives
\begin{equation}
\check{P}=\left(\frac{\beta_{\rm{c}}\check{b}_{\rm{c}}^2}{8\pi}\right)\frac{P}{P_{\rm{c}}}.
\label{e:Pcom}
\end{equation}
Thus $\check{P}$ is the gas pressure $P$ normalized by the local coronal ambient gas
pressure $P_{\rm{c}}$, the gas pressure {\it contrast} with the ambient all along the
embedded field, though $\check{P}$ keeps the units of gas pressure through the external
constant parenthetical coefficient.  The gas pressure contrast $\check{P}$ is found to be
constant all along the embedded field in equilibrium solutions at least within the order
of the embedded to background field scales as described in the next section.

\section{Local Embedded Field Equilibrium}
\label{s:local}

The local part of the separated MHD Eq.\ (\ref{e:MHs5b}), rewritten
\begin{equation}
{\bm\nabla}\check{P}=\check{\bf{L}}-\check{\bf{F}},
\label{e:MHs5b0}
\end{equation}
represents the force balance between the gas pressure contrast
$\check{P}=P/{\bm\Omega}^2$, normalized Lorentz force
$\check{\bf{L}}={\bf{L}}_{\text{f}}/{\bm\Omega}^2$, and normalized residual force
$\check{\bf{F}}={\bf{F}}_{\text{f}}/{\bm\Omega}^2$, all interior functions of the embedded
field. With the equilibrium mainly determined by the static balance of the gradient of the
gas pressure contrast and normalized Lorentz force, the normalized residual force
$\check{\bf{F}}$ has to be relatively small with the normalized Lorentz force
$\check{\bf{L}}$ close to curl free since ${\bm\nabla}{\bm\times}{\bm\nabla}\check{P}=0$.
Small non-curl-free anisotropic Lorentz force $\check{\bf{L}}$ perturbations partial in
their coverage over the embedded-field cross section remain, which can drive dynamical
processes contained in the residual force $\check{\bf{F}}$.

Perturbative series expansions are suggested with the residual force $\check{\bf{F}}$ of
lesser magnitude and prescribed to higher perturbative order
\begin{equation}\begin{split}
&\check{P}=\varepsilon^0\check{P}_0+\varepsilon^1\check{P}_1+\varepsilon^2\check{P}_2+\cdots,\\
&{\bf{B}}=\varepsilon^0{\bf{B}}_0+\varepsilon^1{\bf{B}}_1+\varepsilon^2{\bf{B}}_2+\cdots,\\
&{\bf{L}}=\varepsilon^0{\bf{L}}_0+\varepsilon^1{\bf{L}}_1+\varepsilon^2{\bf{L}}_2+\cdots,\\
&{\bf{L}}_{\rm{c}}=\varepsilon^1{\bf{L}}_{\rm{c}1}+\varepsilon^2{\bf{L}}_{\rm{c}2}+\cdots,\\
&\check{\bf{F}}=\varepsilon^1\check{\bf{F}}_1+\varepsilon^2\check{\bf{F}}_2+\cdots,
\label{e:eps}
\end{split}\end{equation}
with full series for the other Lorentz force forms ${\bf{L}}_{\rm{f}}$ and
$\check{\bf{L}}$ like ${\bf{L}}$, and with the global Lorentz force ${\bf{L}}_{\rm{c}}$
from Eq.\ (\ref{e:MHs4b}) of higher perturbative order based as it is upon a derivative of
the background field. The amplitudes stay with the respective terms with the ordering
parameter $\varepsilon$ kept in algebraic manipulations to identify their relative
magnitudes in powers of the ratio of scales $(r_{\rm{f}}/H_{\rm{Bc}})^n$, for
$H_{\rm{Bc}}$ the scale height of the background field.

With scales of variation in the background field large compared to those of the embedded
field, the terms of the Lorentz force where the background field appears undifferentiated
give a most significant contribution and its derivatives less-significant higher-order
perturbations.  The separation of scales is affected with the differential operator
\begin{equation}
{\bm\nabla}=\varepsilon^0{\bm\nabla}_0+\varepsilon^1{\bm\nabla}_1,
\label{e:Deps}
\end{equation}
with the small-scale ${\bm\nabla}_0$ and large-scale ${\bm\nabla}_1$ spatial derivatives.
In numerical analysis the small- and large-scale derivatives might be separated using
convolution or Fourier spatial filters, but for this paper the scales of the derivatives
are distinguished assuming that the derivative of the rapidly spatially varying part of
the basis vector is zero ${\bm\nabla}_0{\bm\Omega}=0$ in all combinations, as
${\bm\nabla}_0{\bm\times}{\bm\Omega}=0$ giving
${\bm\nabla}{\bm\times}{\bm\Omega}=\varepsilon{\bm\nabla}_1{\bm\times}{\bm\Omega}$ for the
basis vector or background field. The operators ${\bm\nabla}_0$ and ${\bm\nabla}_1$ are
applied exclusively in an enlarged coordinate space for the small-scale embedded field
$(x_0,y_0,z_0)$ and large-scale global $(x_1,y_1,z_1)$ variations, respectively, as
elaborated in Section \ref{s:GS} and Appendix \ref{a:BF1}.

The total magnetic field ${\bf{B}}$ is written as a sum of symmetric $\bar{\bf{B}}$ and
lesser nonsymmetric $\acute{\bf{B}}$ components
\begin{equation}
{\bf{B}}=\bar{\bf{B}}+\acute{\bf{B}},\ \ \text{and}\quad
{\bf{B}}_n=\bar{\bf{B}}_n+\acute{\bf{B}}_n\ \ \text{for $n>0$},
\label{e:epsB0}
\end{equation}
which are evaluated in perturbative orders from the symmetric field definition Eq.\
(\ref{e:eps})
\begin{equation}\begin{split}
&\bar{\bf{B}}=\varepsilon^0{\bf{B}}_0+\varepsilon^1\bar{\bf{B}}_1+\varepsilon^2\bar{\bf{B}}_2,\\
&\acute{\bf{B}}=\varepsilon^1\acute{\bf{B}}_1+\varepsilon^2\acute{\bf{B}}_2+\cdots.
\label{e:epsB1}
\end{split}\end{equation}
The symmetric field series truncates at second perturbative order with its ordered terms
following from Eq.\ (\ref{e:Bsym}) with the faithfully mapped field functions $\check{a}$
and $\check{b}$ in Eqs.\ (\ref{e:diva}) and (\ref{e:divb})
\begin{equation}\begin{split}
&{\bf{B}}_0=\left\{r_{\rm{f}}{\bm\nabla}_0\check{a}{\bm\times}\overline{\bm\Omega}\right\}_{\ssperp0}+\left\{\check{b}\overline{\bm\Omega}\right\}_{\sspar0},\\
&\bar{\bf{B}}_1=\left\{\check{a}{\bm\nabla}_1{\bm\times}r_{\rm{f}}\overline{\bm\Omega}
+r_{\rm{f}}{\bm\nabla}_0\check{a}{\bm\times}({\bm\Omega}-\overline{\bm\Omega})\right\}_{\ssperp1}\\
&\hskip3.3cm+\left\{\check{b}({\bm\Omega}-\overline{\bm\Omega})\right\}_{\sspar1},\\
&\bar{\bf{B}}_2=\left\{\check{a}{\bm\nabla}_1{\bm\times}r_{\rm{f}}({\bm\Omega}-\overline{\bm\Omega})\right\}_{\ssperp2},
\label{e:epsB2}
\end{split}\end{equation}
using the basis vector at the center of the embedded field $\overline{\bm\Omega}$, and
identifying the transverse $\{\}_{\ssperp}$ and longitudinal $\{\}_{\sspar}$ components of
the symmetric field.  The embedded-field half thickness or radius $r_{\rm{f}}$ is
independent of the zeroth-order coordinates and so factors out from under the
${\bm\nabla}_0$ operator, but depends upon the first-order coordinates.  The field
function $\check{a}$ is used rather than the flux function $\alpha=\check{a}r_{\rm{f}}$,
as $\check{a}$ is conserved along basis axis lines and gives solutions that map
consistently with $\check{b}$ as elaborated below.  Small field deviations from symmetry
are allowed taken up by the higher-order nonsymmetric field terms.

The total magnetic ${\bf{B}}$ and symmetric $\bar{\bf{B}}$ components conditioned by
separate continuity constraints, give
\begin{equation}\begin{split}
&0={\bm\nabla}{\bm\cdot}{\bf{B}}=\varepsilon^0{\bm\nabla}_0{\bm\cdot}{\bf{B}}_0
+\varepsilon^1\left({\bm\nabla}_1{\bm\cdot}{\bf{B}}_0+{\bm\nabla}_0{\bm\cdot}{\bf{B}}_1\right)+\cdots,\\
&0={\bm\nabla}{\bm\cdot}\bar{\bf{B}}=\varepsilon^0{\bm\nabla}_0{\bm\cdot}{\bf{B}}_0
+\varepsilon^1\left({\bm\nabla}_1{\bm\cdot}{\bf{B}}_0+{\bm\nabla}_0{\bm\cdot}\bar{\bf{B}}_1\right)+\cdots,
\label{e:epsB3}
\end{split}\end{equation}
and with the vanishing of the first-order $\varepsilon^1$ divergences and
${\bf{B}}_1=\bar{\bf{B}}_1+\acute{\bf{B}}_1$, it follows
${\bm\nabla}_0{\bm\cdot}\acute{\bf{B}}_1=0$.

With the basis vector ${\bm\Omega}$ changing only on the large scale $H_{\rm{Bc}}$, the
difference ${\bm\Omega}-\overline{\bm\Omega}$ compared to $\overline{\bm\Omega}$ is of the
lesser magnitude $r_{\rm{f}}/H_{\rm{Bc}}$ over the embedded-field cross section, giving
${\bm\Omega}=\overline{\bm\Omega}+\varepsilon({\bm\Omega}-\overline{\bm\Omega})$. With the
zeroth-order embedded field ${\bf{B}}_0$ only dependent upon the central
$\overline{\bm\Omega}$, the solution plane $(x,y)$ for the field-function $\check{a}$ and
$\check{b}$ cross section stays perpendicular to $\overline{\bm\Omega}$, defining it as
the $z$ axis within every locale along the embedded field.  The geometric arrangement is
needed to obtain the GS equation within zeroth order as elaborated in the next Section
\ref{ss:L0}. Small deviations from a perpendicular coordinate system produce effects due
to the difference ${\bm\Omega}-\overline{\bm\Omega}$, which get rendered to higher-order
perturbations, as with the first-order perturbed solution developed in Section
\ref{ss:L1}. The Lorentz force interior function $\check{\bf{L}}$ relates to the Lorentz
force local to the embedded field ${\bf{L}}_{\rm{f}}$ in a perturbative series expansion
\begin{equation}\begin{split}
&\check{\bf{L}}=\frac{{\bf{L}}_{\rm{f}}}{{\bm\Omega}^2}
=\frac{\varepsilon^0{\bf{L}}_{\rm{f}0}+\varepsilon^1{\bf{L}}_{\rm{f}1}+\varepsilon^2{\bf{L}}_{\rm{f}2}+\cdots}
{(\overline{\bm\Omega}+\varepsilon({\bm\Omega}-\overline{\bm\Omega}))^2}\\
&=\frac{{\bf{L}}_{\rm{f}0}}{\overline{\bm\Omega}^2}+\varepsilon\left(\frac{{\bf{L}}_{\rm{f}1}}{\overline{\bm\Omega}^2}
-2{\bf{L}}_{\rm{f}0}\frac{\overline{\bm\Omega}\cdot({\bm\Omega}-\overline{\bm\Omega})}{\overline{\bm\Omega}^{\hskip1pt 4}}\right)+\mathcal{O}[\varepsilon^2]\\
&=\varepsilon^0\check{\bf{L}}_0+\varepsilon^1\check{\bf{L}}_1+\varepsilon^2\check{\bf{L}}_2+\cdots,
\label{e:iL}
\end{split}\end{equation}
taking into account small deviations in the basis vector away from its value at the center
of the embedded field.

\subsection{Static Gas-Magnetic Force Balance}
\label{ss:L0}

The zeroth-order interior function for the isotropic gas pressure $\check{P}_0$ satisfies
the static balance
\begin{equation}
{\bm\nabla}_0\check{P}_0=\check{\bf{L}}_0,
\label{e:GS0}
\end{equation}
from the local Eq.\ (\ref{e:MHs5b0}), with the residual force $\check{\bf{F}}$ relatively
small, $\check{\bf{F}}_0=0$.

The zeroth-order Lorentz force is written
${\bf{L}}_0=({\bm\nabla}_0{\bm\times}{\bf{B}}_0){\bm\times}{\bf{B}}_0/(4\pi)$, and with
the ordered terms from Eq.\ (\ref{e:Deps}) -- (\ref{e:epsB2}) leads to
\begin{equation}\begin{split}
\frac{4\pi}{\overline{\bm\Omega}^2}{\bf{L}}_{\rm{f}0}&=\left\{r_{\rm{f}}^2({\bm\nabla}_0{\bm\times}({\bm\nabla}_0\check{a}{\bm\times}\hat{\bf{e}}_{\Omega})){\bm\times}({\bm\nabla}_0\check{a}{\bm\times}\hat{\bf{e}}_{\Omega})\right\}_{\ssperp\ssperp}\\
&\quad+\left\{r_{\rm{f}}\check{b}({\bm\nabla}_0{\bm\times}({\bm\nabla}_0\check{a}{\bm\times}\hat{\bf{e}}_{\Omega})){\bm\times}\hat{\bf{e}}_{\Omega}\right\}_{\ssperp\sspar}\\
&\quad+\left\{r_{\rm{f}}{\bm\nabla}_0\check{b}{\bm\times}{\bm\nabla}_0\check{a}\right\}_{\sspar\ssperp}
-\left\{\check{b}{\bm\nabla}_0\check{b}\right\}_{\sspar\sspar}.
\label{e:L0x0}
\end{split}\end{equation}
The four cross terms in curly brackets are identified by their contributing transverse
$\perp$ and longitudinal $\parallel$ symmetric magnetic field components from Eqs.\
(\ref{e:Bsym}) or (\ref{e:epsB2}).  With the global Lorentz force ${\bf{L}}_{\rm{c}}$ of
higher perturbative order, the Lorentz force local to the embedded field defined
${\bf{L}}_{\rm{f}}={\bf{L}}-{\bf{L}}_{\rm{c}}$ gives ${\bf{L}}_{\rm{f}0}={\bf{L}}_0$ in
zeroth order.  The global field is considered with the perturbative Lorentz force in
Sections \ref{ss:L1} and \ref{ss:Lc}. The unit vector
$\hat{\bf{e}}_{\Omega}=\overline{\bm\Omega}/|\overline{\bm\Omega}|$ is parallel to the
central basis vector $\overline{\bm\Omega}$ and defines the ${\bm\nabla}z$ axis. The
squared central basis vector $\overline{\bm\Omega}^2$ factors out of the zeroth-order
expression.

The cross product ${\bm\nabla}_0\check{a}{\bm\times}\hat{\bf{e}}_{\Omega}$, which appears
twice in the first Lorentz force curly bracket $\{\}_{\ssperp\ssperp}$, is a vector
perpendicular to both its contained vectors ${\bm\nabla}_0\check{a}$, which lies in the
$(x,y)$ plane, and $\hat{\bf{e}}_{\Omega}$, which points in ${\bm\nabla}z$, and so also
lies in the $(x,y)$ plane but perpendicular to ${\bm\nabla}_0\check{a}$.  The
${\bm\nabla}_0$ operator decomposes into two nonzero vector elements
${\bm\nabla}_0\rightarrow(\partial/\partial x_0,\partial/\partial y_0,0)$, so in the curl
of the cross product
${\bm\nabla}_0{\bm\times}({\bm\nabla}_0\check{a}{\bm\times}\hat{\bf{e}}_{\Omega})$, the
leading ${\bm\nabla}_0$ operator affects a vector lying in the $(x,y)$ plane acting under
a cross product and any nontrivial resultant
${\bm\nabla}_0{\bm\times}({\bm\nabla}_0\check{a}{\bm\times}\hat{\bf{e}}_{\Omega})$ has to
be parallel to ${\bm\nabla}z$ or $\hat{\bf{e}}_{\Omega}$. Then the cross product of
${\bm\nabla}_0{\bm\times}({\bm\nabla}_0\check{a}{\bm\times}\hat{\bf{e}}_{\Omega})$ with
${\bm\nabla}_0\check{a}{\bm\times}\hat{\bf{e}}_{\Omega}$ is in the $(x,y)$ plane due to
the vector
${\bm\nabla}_0{\bm\times}({\bm\nabla}_0\check{a}{\bm\times}\hat{\bf{e}}_{\Omega})$ and in
the plane containing both ${\bm\nabla}_0\check{a}$ and $\hat{\bf{e}}_{\Omega}$ due to
${\bm\nabla}_0\check{a}{\bm\times}\hat{\bf{e}}_{\Omega}$, and so must always point along
the intersecting line ${\bm\nabla}_0\check{a}$.  Hence the curly bracket
$\{\}_{\ssperp\ssperp}$ separates
\begin{equation}
\left\{\right\}_{\ssperp\ssperp}=\Lambda_0{\bm\nabla}_0\check{a},
\label{e:cL0}
\end{equation}
for a scalar transverse Lorentz force kernel $\Lambda_0$. The relation is not only
applicable in Cartesian and cylindrical systems around a straight $z$ central degenerate
axis of astrophysical interest, but also in any orthogonal coordinate system and
basis vector choice.  Relations in this paper such as this one have been validated using
Mathematica \citep{Wolfram2003}, testing where applicable in all 14 orthogonal coordinate
systems with each of their 3 axes taken as the unit basis vector $\hat{\bf{e}}_{\Omega}$.

The transverse Lorentz force kernel $\Lambda_0$ is a zeroth-order operator expression
involving the transverse field function $\check{a}$ and coordinate-system dependent.  It
contains the $r_{\rm{f}}^2$ factor from $\{\}_{\ssperp\ssperp}$ in ${\bf{L}}_{\rm{f}0}$ in
Eq.\ (\ref{e:L0x0}), and is written out for Cartesian and cylindrical systems around a
longitudinal $z$ degenerate basis vector in Section \ref{s:GS}. With Eq.\ (\ref{e:cL0})
the zeroth-order Lorentz force part from Eq.\ (\ref{e:L0x0}) becomes
\begin{equation}\begin{split}
4\pi\check{\bf{L}}_0&=\Lambda_0{\bm\nabla}_0\check{a}
+r_{\rm{f}}\check{b}({\bm\nabla}_0{\bm\times}({\bm\nabla}_0\check{a}{\bm\times}\hat{\bf{e}}_{\Omega})){\bm\times}\hat{\bf{e}}_{\Omega}\\
&\quad\quad-r_{\rm{f}}{\bm\nabla}_0\check{a}{\bm\times}{\bm\nabla}_0\check{b}-\tfrac{1}{2}{\bm\nabla}_0\check{b}^2,
\label{e:L0x1}
\end{split}\end{equation}
writing the local Lorentz force as an embedded-field interior function
$\check{\bf{L}}_0={\bf{L}}_{\rm{f}0}/\overline{\bm\Omega}^2$ from the zeroth-order term in
the expansion Eq.\ (\ref{e:iL}).

For Eq.\ (\ref{e:GS0}) to be satisfied, the curl of the Lorentz force interior function
must vanish ${\bm\nabla}_0{\bm\times}\check{\bf{L}}_0=0$, meaning that the curl of each of
the separate terms of Eq.\ (\ref{e:L0x1}) must be zero as they are independent. The fourth
term is always zero under the curl.  For the curl of the first term
$\Lambda_0{\bm\nabla}_0\check{a}$ to be zero, the transverse kernel $\Lambda_0$
differential expression must leave a functional dependence
$\Lambda_0=\check{\Lambda}_0[\check{a}]$, for $\check{\Lambda}_0[\check{a}]$ an arbitrary
but exclusive function of $\check{a}$ without any separate $r_{\rm{f}}$ dependencies.  The
external $r_{\rm{f}}^2$ factor in $\Lambda_0$ cancels out naturally in all properly mapped
equilibria as demonstrated in the solutions in Section \ref{s:GS}.

The curl of the third term would vanish if the cross product of
${\bm\nabla}_0\check{a}{\bm\times}{\bm\nabla}_0\check{b}$ were a potential field, but
possible potential embedded field solutions are of limited applicability and appear to be
solitary and specific. One such is ${\bm\nabla}z$ defined by the Cartesian coordinate
relation ${\bm\nabla}z={\bm\nabla}x{\bm\times}{\bm\nabla}y$, which could represent
perpendicularly linearly varying fields $\check{a}\rightarrow x$ and $\check{b}\rightarrow
y$ but these are of unlimited spatial extent and unbounded, and are not suitable for
curving astrophysical magnetic field geometries anyway. Arbitrary fields are allowed with
the cross product ${\bm\nabla}_0\check{a}{\bm\times}{\bm\nabla}_0\check{b}$ a constant
vector, but since both ${\bm\nabla}_0\check{a}$ and ${\bm\nabla}_0\check{b}$ must go to
zero outside the embedded field, that constant has to be zero. With the cross product
zero, ${\bm\nabla}_0\check{a}{\bm\times}{\bm\nabla}_0\check{b}=0$, its three underlying
Jacobian $2\times2$ determinants must be zero with at least one nontrivially so, implying
the possibly multivalued functional dependence $\check{a}=\check{a}[\check{b}]$ or the
inverse $\check{b}=\check{b}[\check{a}]$.

The functional dependence $\check{b}=\check{b}[\check{a}]$ applies around any given
spatial locale, but with both $\check{b}$ and $\check{a}$ staying constant along
background field lines in Eqs.\ (\ref{e:divb}) and (\ref{e:diva}), they are similarly
mapped along ${\bm\Omega}$ lines and leave a consistent functional dependence
$\check{b}[\check{a}]$ that connects all locales with a single global functional relation.
Small deviations of first order $r_{\rm{f}}/H_{\rm{Bc}}$ arise in a nonpotential
background field, but these are in the range of the nonsymmetric field deviations
$\acute{\bf{B}}$ always allowed in the higher-order perturbed Lorentz forces described in
the next Section \ref{ss:L1}.

The second term in Eq.\ (\ref{e:L0x1}) is always zero in Cartesian and cylindrical
coordinate systems with their longitudinal $z$ axes corresponding to the degenerate basis
vector. In coordinate systems and axis designations where it is not zero, it has to be
perpendicular to the unit basis vector $\hat{\bf{e}}_{\bm\Omega}$, but never parallel to
${\bm\nabla}_0\check{a}$ and so not parallel to the other terms in the equation. In
coordinate designations and basis-vector assignments where the second term vanishes, as in
all solutions of astrophysical interest, the zeroth-order Lorentz force part from Eq.\
(\ref{e:L0x1}) is uniformly directed in ${\bm\nabla}_0\check{a}$,
\begin{equation}
4\pi\check{\bf{L}}_0=\left(\check{\Lambda}_0[\check{a}]-\check{b}\check{b}'[\check{a}]\right){\bm\nabla}_0\check{a},
\label{e:L0x2}
\end{equation}
using the prime $\check{b}'[\check{a}]$ to denote the derivative with respect to the
argument as usual.

With $\check{\bf{L}}_0$ proportional to ${\bm\nabla}_0\check{a}$, $\check{P}_0$ in Eq.\
(\ref{e:GS0}) must be a function of $\check{a}$ too, $\check{P}_0=\check{P}_0[\check{a}]$,
giving ${\bm\nabla}_0\check{P}_0=\check{P}_0'[\check{a}]{\bm\nabla}_0\check{a}$. The
zeroth-order gas pressure contrast satisfies the continuity relation
\begin{equation}
\overline{\bm\Omega}{\bm\cdot}{\bm\nabla}_0\check{P}_0[\check{a}]=
\check{P}_0'[\check{a}]\overline{\bm\Omega}{\bm\cdot}{\bm\nabla}_0\check{a}=0,
\label{e:divP0}
\end{equation}
using the continuity constraint from Eq.\ (\ref{e:diva}) in zeroth order, and the gas
pressure contrast $\check{P}$ is constant along basis vector or background field lines
within principal order too. Then the pressure-balance relation from Eq.\ (\ref{e:GS0})
becomes
\begin{equation}
4\pi\check{P}_0'[\check{a}]{\bm\nabla}_0\check{a}=
\left(\check{\Lambda}_0[\check{a}]-\check{b}\check{b}'[\check{a}]\right){\bm\nabla}_0\check{a},
\label{e:GS1}
\end{equation}
which embodies the GS equation as it is developed in a number of places in the scientific
literature for different magnetic field geometries \citep{Dungey1953a, Lust+Schluter1954,
Lust+Schluter1957, Grad+Rubin1958, Shafranov1958, Shafranov1966}.

Different types of force-free solutions are found with the vanishing of each of the three
terms in Eq.\ (\ref{e:GS1}): transverse force free with $\check{\Lambda}_0[\check{a}]=0$,
longitudinal force free with $\check{b}'[\check{a}]=0$, and the usual gas pressure force
free with $\check{P}_0'[\check{a}]=0$.  Gas pressure variations remain in the first two,
balanced by the longitudinal or transverse terms, respectively, and disappear in the third
with the transverse and longitudinal forces balancing each other.

\subsection{First-Order Lorentz Force Perturbation}
\label{ss:L1}

The less significant first-order perturbative force balance of Eq.\ (\ref{e:MHs5b0}) is
expanded
\begin{equation}
{\bm\nabla}_0\check{P}_1+{\bm\nabla}_1\check{P}_0=\check{\bf{L}}_1-\check{\bf{F}}_1,
\label{e:MHs5b1}
\end{equation}
including the small residual force $\check{\bf{F}}_1$.  The overall Lorentz force
${\bf{L}}=({\bm\nabla}{\bm\times}{\bf{B}}){\bm\times}{\bf{B}}/(4\pi)$ must always vanish
in the direction of the magnetic field with ${\bf{B}}{\bm\cdot}{\bf{L}}=0$. Substituting
with the series from Eq.\ (\ref{e:eps}) gives
\begin{equation}\begin{split}
0={\bf{B}}{\bm\cdot}{\bf{L}}&=({\bf{B}}_0+\varepsilon{\bf{B}}_1+\cdots){\bm\cdot}({\bf{L}}_0+\varepsilon{\bf{L}}_1+\cdots)\\
&={\bf{B}}_0{\bm\cdot}{\bf{L}}_0+\varepsilon({\bf{B}}_1{\bm\cdot}{\bf{L}}_0+{\bf{B}}_0{\bm\cdot}{\bf{L}}_1)+\varepsilon^2\cdots,
\label{e:BL0}
\end{split}\end{equation}
and with the dot product zero in each perturbative order,
\begin{equation}
{\bf{B}}_0{\bm\cdot}{\bf{L}}_0=0,\quad
{\bf{B}}_0{\bm\cdot}{\bf{L}}_1+{\bf{B}}_1{\bm\cdot}{\bf{L}}_0=0,\quad\cdots.
\label{e:BL1}
\end{equation}

In more explicit terms the perturbed Lorentz force expands using the differential operator
${\bm\nabla}={\bm\nabla}_0+\varepsilon{\bm\nabla}_1$,
\begin{equation}\begin{split}
4\pi{\bf{L}}_1&=
\left({\bm\nabla}_0{\bm\times}{\bf{B}}_1\right){\bm\times}{\bf{B}}_0
+\left({\bm\nabla}_1{\bm\times}{\bf{B}}_0\right){\bm\times}{\bf{B}}_0\\
&\quad\quad+\left({\bm\nabla}_0{\bm\times}{\bf{B}}_0\right){\bm\times}{\bf{B}}_1,
\label{e:BL3}
\end{split}\end{equation}
and in its dot product with ${\bf{B}}_0$ leaves
\begin{equation}\begin{split}
{\bf{B}}_0{\bm\cdot}{\bf{L}}_1
&=\frac{1}{4\pi}{\bf{B}}_0{\bm\cdot}\left(\left({\bm\nabla}_0{\bm\times}{\bf{B}}_0\right){\bm\times}{\bf{B}}_1\right)\\
&=-\frac{1}{4\pi}{\bf{B}}_1{\bm\cdot}\left(\left({\bm\nabla}_0{\bm\times}{\bf{B}}_0\right){\bm\times}{\bf{B}}_0\right)
=-{\bf{B}}_1{\bm\cdot}{\bf{L}}_0,
\label{e:BL4}
\end{split}\end{equation}
reproducing the first-order perturbed relation in Eq.\ (\ref{e:BL1}).

From either Eq.\ (\ref{e:BL1}) or (\ref{e:BL4}), it follows that the first-order Lorentz
force perturbative component alone does {\it not} vanish in its dot product with the
magnetic field
\begin{equation}
{\bf{B}}{\bm\cdot}\varepsilon{\bf{L}}_1=\varepsilon{\bf{B}}_0{\bm\cdot}{\bf{L}}_1+\mathcal{O}[\varepsilon^2]=
-\varepsilon{\bf{B}}_1{\bm\cdot}{\bf{L}}_0+\mathcal{O}[\varepsilon^2],
\label{e:BL2}
\end{equation}
as only ${\bf{L}}_1$ enters into the first-order force balance Eq.\ (\ref{e:MHs5b1}).
Being nonzero along field lines, the first-order Lorentz force $\check{\bf{L}}_1$ can
drive flows within the allowances of flow continuity and the boundary conditions or be
attenuated by mixing or dissipative effects in the residual force $\check{\bf{F}}_1$. A
Lorentz force ${\bf{L}}_1$ that lies along ${\bf{B}}$ might seem counter intuitive, but
very small changes in the direction between the perturbed field ${\bf{B}}_1$ and the mean
${\bf{B}}$ or zeroth-order ${\bf{B}}_0$ can leave a net nonzero first-order Lorentz force
component along magnetic field lines as in Eq.\ (\ref{e:BL4}).

The first-order Lorentz force interior function from Eq.\ (\ref{e:BL3}) fully expands
\begin{equation}\begin{split}
&4\pi\overline{\bm\Omega}^2\check{\bf{L}}_1=4\pi\left({\bf{L}}_1-{\bf{L}}_{\rm{c}1}
-2{\bf{L}}_0\frac{\overline{\bm\Omega}\cdot({\bm\Omega}-\overline{\bm\Omega})}{\overline{\bm\Omega}^2}\right)\\
&=\left\{\left({\bm\nabla}_0{\bm\times}\bar{\bf{B}}_1\right){\bm\times}{\bf{B}}_0\right\}_1
+\left\{\left({\bm\nabla}_1{\bm\times}{\bf{B}}_0\right){\bm\times}{\bf{B}}_0\right\}_2\\
&+\left\{\left({\bm\nabla}_0{\bm\times}{\bf{B}}_0\right){\bm\times}\bar{\bf{B}}_1\right\}_3\\
&+\left\{\left({\bm\nabla}_0{\bm\times}\acute{\bf{B}}_1\right){\bm\times}{\bf{B}}_0
+\left({\bm\nabla}_0{\bm\times}{\bf{B}}_0\right){\bm\times}\acute{\bf{B}}_1\right\}_4\\
&-4\pi{\bf{L}}_{\rm{c}1}
-2\left(\left({\bm\nabla}_0{\bm\times}{\bf{B}}_0\right){\bm\times}{\bf{B}}_0\right)\frac{\overline{\bm\Omega}\cdot({\bm\Omega}-\overline{\bm\Omega})}{\overline{\bm\Omega}^2},
\label{e:L1x1}
\end{split}\end{equation}
using $\check{\bf{L}}_1$ from Eq.\ (\ref{e:iL}),
${\bf{L}}_{\rm{f}1}={\bf{L}}_1-{\bf{L}}_{\rm{c}1}$, and ${\bf{L}}_{\rm{f}0}={\bf{L}}_0$,
and decomposing the magnetic field into symmetric and small nonsymmetric components from
Eqs.\ (\ref{e:epsB0}) and (\ref{e:epsB1}).  The global Lorentz force ${\bf{L}}_{\rm{c}}$
is written out in the next Section \ref{ss:Lc}.

A variety of deviations from the perturbed embedded field equilibrium are possible due to
departures from field symmetry. However the three-element small nonsymmetric vector field
$\acute{\bf{B}}_1$ seems limited in its ability to offset longitudinal Lorentz force
effects. With one interesting choice $\acute{\bf{B}}_1=-\bar{\bf{B}}_1$, the $\{\}_4$
bracket cancels out both the $\{\}_1$ and $\{\}_3$ brackets in Eq.\ (\ref{e:L1x1}), but
still leaves $\{\}_2$, besides not necessarily satisfying the separate continuity relation
${\bm\nabla}_0{\bm\cdot}\acute{\bf{B}}_1=0$ derived following Eq.\ (\ref{e:epsB3}).

This paper explores numerically the distinctive features of longitudinal forces due to the
Lorentz force $\check{\bf{L}}_1$ in Eq.\ (\ref{e:L1x1}) in the ideal limit of pure
transverse-longitudinal symmetry, and due to the second pressure gradient in Eq.\
(\ref{e:MHs5b1}) with a nonconstant $\check{P}_0[\check{a}]$ over the embedded-field cross
section.  The embedded field may naturally tend to symmetry and the longitudinal forces
are well matched to the velocity forcing term.  The perturbed gas pressure gradient
${\bm\nabla}_0\check{P}_1$ points perpendicular to the basis vector ${\bm\Omega}$ and so
can contribute little to flows and is not considered either.  The pertinent longitudinal
force is expanded
\begin{equation}\begin{split}
&\quad{\bf{B}}_0{\bm\cdot}\left(\check{\bf{L}}_1-{\bm\nabla}_1\check{P}_0\right)=\\
&\frac{{\bf{B}}_0}{\overline{\bm\Omega}^2}{\bm\cdot}
\left(\frac{1}{4\pi}\left({\bm\nabla}_0{\bm\times}{\bf{B}}_0\right){\bm\times}\bar{\bf{B}}_1
-{\bf{L}}_{\rm{c}1}\right)-\frac{d\check{P}_0}{d\check{a}}{\bf{B}}_0{\bm\cdot}{\bm\nabla}_1\check{a}.
\label{e:L1x2}
\end{split}\end{equation}
No gradients ${\bm\nabla}_1\check{b}$ occur in the expression, so the functional
dependence $\check{b}[\check{a}]$ from the zeroth-order force balance is sufficient for
first-order longitudinal forces even in a nonpotential basis vector. Perturbed
longitudinal forces are studied using symbolic computer processing with Mathematica as
formulated in Appendix \ref{a:BF1} with numerical examples derived for different
equilibrium field functions $\check{a}$ and $\check{b}$, and background field geometries
or basis vectors ${\bm\Omega}$ of astrophysical interest in the subsections of Section
\ref{s:GS}.

\subsection{Lorentz Force in the External Ambient}
\label{ss:Lc}

The Lorentz force due to the background field introduced with Eq. (\ref{e:MHs2}) comes out
of the $\{\}_2$ term in the perturbed Lorentz force $\check{\bf{L}}_1$ of Eq.\
(\ref{e:L1x1}).  It is expanded
\begin{equation}\begin{split}
4\pi{\bf{L}}_{\rm{c}}&=\frac{P}{{P_{\rm{c}}}}({\bm\nabla}{\bm\times}{\bf{B}}_{\rm{c}}){\bm\times}{\bf{B}}_{\rm{c}}
=\frac{8\pi\check{P}}{\beta_{\rm{c}}}({\bm\nabla}{\bm\times}{\bm\Omega}){\bm\times}{\bm\Omega}\\
&=\varepsilon^1\left\{\frac{8\pi\check{P}_0}{\beta_{\rm{c}}}
({\bm\nabla}_1{\bm\times}\overline{\bm\Omega}){\bm\times}\overline{\bm\Omega}\right\}_{\rm{c}1}+\mathcal{O}[\varepsilon^2],
\label{e:Lc0}
\end{split}\end{equation}
using Eq.\ (\ref{e:Bcpar}) and (\ref{e:Pcom}) across the second equality.  Expanding in a
perturbative series across the third equality gives the first-order contribution
${\bf{L}}_{\rm{c}1}=\{\}_{\rm{c}1}$ required for Eqs.\ (\ref{e:L1x1}) and (\ref{e:L1x2}).

Outside the embedded field ${\bf{B}}_0=\check{b}_{\rm{c}}\overline{\bm\Omega}$, and the
longitudinal force due to the background field ${\bf{L}}_{\rm{c}1}$ in Eq.\ (\ref{e:L1x2})
vanishes.  The residual longitudinal Lorentz force is zero there too as the curl
${\bm\nabla}_0{\bm\times}{\bf{B}}_0=\check{b}_{\rm{c}}{\bm\nabla}_0{\bm\times}\overline{\bm\Omega}=0$.
As $\check{a}$ is a zero constant there, the longitudinal perturbed pressure gradient term
$(d\check{P}_0/d\check{a}){\bf{B}}_0{\bm\cdot}{\bm\nabla}_1\check{a}$ vanishes also, so
first-order longitudinal perturbative forces always disappear outside embedded fields.

\section{Local GS Equilibrium}
\label{s:GS}

The pressure-balance relation in Eq.\ (\ref{e:GS0}) with the principal zeroth-order
interior Lorentz force in Eq.\ (\ref{e:GS1}) with the common vector factor
${\bm\nabla}_0\check{a}$ divided out leaves the GS equation
\begin{equation}
\check{\Lambda}_0[\check{a}]=\frac{d}{d\check{a}}
\Bigl(4\pi\check{P}_0[\check{a}]+\tfrac{1}{2}\check{b}[\check{a}]^2\Bigr).
\label{e:GS2}
\end{equation}
The functional condition $\check{b}=\check{b}[\check{a}]$ limits the choices that are
possible for the longitudinal field function $\check{b}$ for a given spatial transverse
field function $\check{a}$, and the functional relation Eq.\ (\ref{e:GS2}) determines the
interior gas pressure $\check{P}_0[\check{a}]$ for overall force balance.  On the other
hand, the relation $\Lambda_0=\check{\Lambda}_0[\check{a}]$ is a differential equation
that determines the transverse field function $\check{a}$, where $\Lambda_0$ is the
Lorentz force kernel differential expression for $\check{a}$ for the geometry of interest
and $\check{\Lambda}_0[\check{a}]$ any well behaved exclusive function of $\check{a}$ like
a polynomial.

The 2D GS equation is relevant only in certain geometries, and leaves just three basic
forms with longitudinally oriented basis vectors that appear relevant for astrophysical
conditions:\ a 1D current sheet, an azimuthally constant `simply twisted' flux tube, and a
flux tube with a periodic azimuthal tessellation in its outer annulus, as elaborated in
the next three subsections, respectively.

\subsection{Current Sheet}
\label{ss:GScs}

The zeroth-order solution to the basic differential equation
$\Lambda_0=\check{\Lambda}_0[\check{a}]$ gives the transverse field function $\check{a}$
as a 2D snapshot in its cross-sectional $(x_0,y_0)$ distribution. Like what might be
evident in the arcade magnetic field sketch of Figure \ref{f:arcade}, large-scale
variations enter into the zeroth-order current-sheet equilibrium as its $x_0$ thickness
changes along its length.  These smoothly connect adjacent 2D cross sections in 3D as the
current sheet is mapped so that its transverse field function $\check{a}$ stays constant
following slowly changing background field lines in $z_1$ in accord with the continuity
Eq.\ (\ref{e:diva}), that is with
\begin{equation}
\check{a}=\check{a}\left[\frac{x_0}{r_{\rm{f}}[z_1]}\right],
\label{e:cs0}
\end{equation}
with $r_{\rm{f}}[z_1]$ the characteristic half thickness of the current sheet defined to
follow its slow expansion and contraction within the lines of the changing background
field.

\begin{figure*}[htbp!]
\centering\noindent
\centerline{\includegraphics[width=0.8\textwidth]{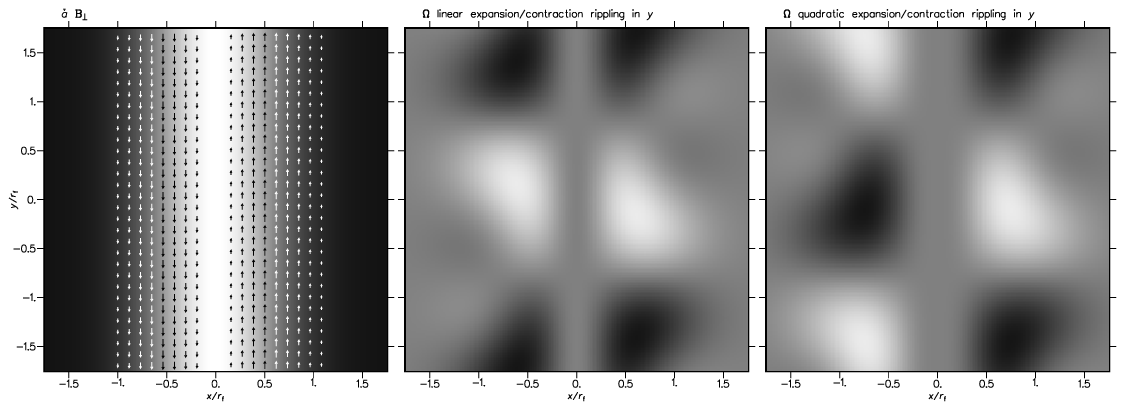}}
\caption{Current-sheet cross section for a Gaussian transverse field function
$\check{a}[\tilde{x}]$ displayed in shades of gray with transverse field vectors
$\bar{\bf{B}}_{\ssperp}$ overlayed (left panel). Longitudinal perturbed forces for
contraction, expansion, and contraction again in $z$ into the plane of the figure in a
slow $y$ (vertical) ripple are shown for linearly and quadratically changing background
fields (right two panels).}
\label{f:csfl}
\end{figure*}

The half-thickness $r_{\rm{f}}$ is mainly a function of the longitudinal $z_1$, but slow
smooth dependencies on $(x_1,y_1)$ across the embedded field can be introduced to allow
large-scale deviations from an overall uniform magnification at a given $z_1$ in the
changing background field.  Such distortions still give faithful field-function mappings
in Eq.\ (\ref{e:diva}) though they can lead to geometric discrepancies from the allowed
equilibrium, which may become a source of instability. In the final evaluation of
expressions, the coordinates $(x_0,y_0,z_0)$ for the small-scale variations and
$(x_1,y_1,z_1)$ for the large-scale variations are equated with $x\rightarrow x_0=x_1$,
$y\rightarrow y_0=y_1$, around some reference $z\rightarrow z_0=z_1$.

The transverse Lorentz force kernel from Eqs.\ (\ref{e:L0x0}) and (\ref{e:cL0}) expands in
the current-sheet 1D Cartesian geometry
\begin{equation}
\Lambda_0=-r_{\rm{f}}[z_1]^2\frac{\partial^2\check{a}}{\partial x_0^2}
=-\frac{\partial^2\check{a}[\tilde{x}]}{\partial\tilde{x}^2},
\label{e:cs1}
\end{equation}
for $\tilde{x}=x_0/r_{\rm{f}}[z_1]$ a dimensionless cross-sectional $x$ coordinate, with
the half thickness $r_{\rm{f}}[z_1]$ treated as a constant under the $\partial/\partial
x_0$ operator.  With the cancellation of the $r_{\rm{f}}^2$ outer factor, the operator
$\Lambda_0$ expression gives back a function $\check{\Lambda}_0[\tilde{x}]$ for any 1D
function of $\check{a}[\tilde{x}]$, which can be seen to be an allowed solution since
$\tilde{x}$ can become the independent variable in the zeroth-order pressure balance
relation Eq.\ (\ref{e:GS1}) from Section \ref{ss:L0} or the GS Eq.\ (\ref{e:GS2}) with the
change of variables ${\bm\nabla}\check{a}=\check{a}'[\tilde{x}]{\bm\nabla}\tilde{x}$,
$\check{\Lambda}_0[\check{a}]\rightarrow\check{\Lambda}_0[\tilde{x}]$,
$\check{P}_0[\check{a}]\rightarrow\check{P}_0[\tilde{x}]$,
$\check{b}[\check{a}]\rightarrow\check{b}[\tilde{x}]$, and
$\partial/\partial{a}\rightarrow(\partial/\partial\tilde{x})/\check{a}'[\tilde{x}]$.

Cartesian solutions $\check{a}[\tilde{x},\tilde{y}]$ to the 2D differential equation
$\Lambda_0=\check{\Lambda}_0[\check{a}]$ for $\Lambda_0$ acting in both $x_0$ and $y_0$
might be considered but these require that $\check{\Lambda}_0[\check{a}]$ be purely a
function $\check{a}$, unless of course $\check{a}[\tilde{x},\tilde{y}]$ is really 1D as
through a coordinate rotation. In 2D only limited functional forms for
$\check{\Lambda}_0[\check{a}]$ are possible, like different powers
$\check{\Lambda}_0[\check{a}]=\check{a}^n$, but these do not appear to contain any
possibly meaningful solar solutions.  The 2D case $\Lambda_0=0$ gives
$\check{a}[\tilde{x},\tilde{y}]$ linearly varying in $\tilde{x}$ and $\tilde{y}$, but this
solution is unphysical as it is of unlimited spatial extent and unbounded.

With the 1D transverse field function $\check{a}[\tilde{x}]$, the longitudinal field
function normally takes the form
\begin{equation}
\check{b}=\check{b}\left[\check{a}[\tilde{x}]\right],\ \ \text{so}\quad
{\bm\nabla}_0\check{b}=\check{b}'[\check{a}]\check{a}'[\tilde{x}]{\bm\nabla}_0\tilde{x},
\label{csb1}
\end{equation}
using the chain rule. However for any 1D spatial function $\check{b}[\tilde{x}]$, the
gradients of the two fields are each parallel to the normalized coordinate:\
${\bm\nabla}_0\check{b}\parallel{\bm\nabla}_0\tilde{x}$ and
${\bm\nabla}_0\check{a}\parallel{\bm\nabla}_0\tilde{x}$, so they must always be parallel
to each other ${\bm\nabla}_0\check{a}\parallel{\bm\nabla}_0\check{b}$, with their cross
product zero ${\bm\nabla}_0\check{a}{\bm\times}{\bm\nabla}_0\check{b}=0$, as required for
the curl-free zeroth-order Lorentz force in Eq.\ (\ref{e:L0x2}).  Any properly behaved 1D
spatial function $\check{b}[\tilde{x}]$ is allowed independent of the choice of
$\check{a}[\tilde{x}]$.

The longitudinal field function $\check{b}[\tilde{x}]$ must be continuous inside the current
sheet and change to $\check{b}_{\rm{c}}$ at its boundaries, though not necessarily
smoothly there as across a boundary tangential discontinuity.  The gas pressure
$\check{P}_0[\tilde{x}]$ offsets the changing $\check{b}[\tilde{x}]^2$ integrating the GS
Eq.\ (\ref{e:GS2})
\begin{equation}
\check{P}_0[\tilde{x}]+\frac{\check{b}[\tilde{x}]^2}{8\pi}=
\check{P}_{\rm{c}}+\frac{\check{b}_{\rm{c}}^2}{8\pi}
-\frac{1}{4\pi}\int_{\tilde{x}}^{\infty}{\check{\Lambda}_0[\tilde{x}]\frac{\partial\check{a}}{\partial\tilde{x}}d\tilde{x}},
\label{e:PBdif0}
\end{equation}
with the integral over $\check{\Lambda}_0[\tilde{x}]$ extending from the given $\tilde{x}$
location within the current sheet to outside it.

In Figure \ref{f:csfl}, a Gaussian-shaped transverse field function $\check{a}[\tilde{x}]$
is depicted in $(x_0,y_0)$ at a given location $z_1$ along the current sheet overlayed
with the 2D transverse field vectors
$\bar{\bf{B}}_{\ssperp}\propto(\partial\check{a}/\partial y_0,-\partial\check{a}/\partial
x_0)$ in the left panel, and longitudinal perturbed forces shown for a $z_1$ directed
basis vector or background field linearly and quadratically changing in amplitude in $z_1$
in the right two panels, respectively. The longitudinal force is displayed around zero
(gray) with positive (white) into the plane of the figure, and negative (black) out of the
plane, and illustrated for a contracting, expanding, and then contracting basis vector as
a slow ripple in the vertical $y_1$. Longitudinal forces always disappear in the ambient,
but the smooth Gaussian transverse field function leaves a little residual for $|x|\gtrsim
r_{\rm{f}}$.  Of course longitudinal forces always disappear where the basis vector
${\bm\Omega}$ is uniform in $z$, as where the slow ripple in the vertical $y$ passes
through zero in the figure.

In the current-sheet solutions longitudinal forces are mainly determined by gas pressure
gradients, taking varied forms depending upon the function $\check{b}[\check{a}]$. A
quadratic longitudinal field function $\check{b}[\check{a}]$ with a constant offset was
used for the right two figure panels. A quadratic or higher-order dependence in
$\check{b}[\check{a}]$ allows a single-signed longitudinal magnetic field in the flux tube
unrestricted in amplitude compared to a possibly sign-varying transverse field, without
imposing a fixed offset, as that is the globally constant asymptotic $\check{b}_{\rm{c}}$
in a smoothly varying field function $\check{b}$ across the embedded-field outer boundary.
The geometry of the expansion of the basis vector ${\bm\Omega}$ greatly affects the
cross-sectional longitudinal force distribution as illustrated in the right two panels of
the figure. Various mixtures of cross-sectional arrangements from those illustrated are
obtained with different $\check{b}[\check{a}]$ and ${\bm\Omega}$ expansion geometries in
$z_1$.

\subsection{Simply Twisted Flux Tube}
\label{ss:GSft}

\begin{figure*}[htbp!]
\centering\noindent
\centerline{\includegraphics[width=0.8\textwidth]{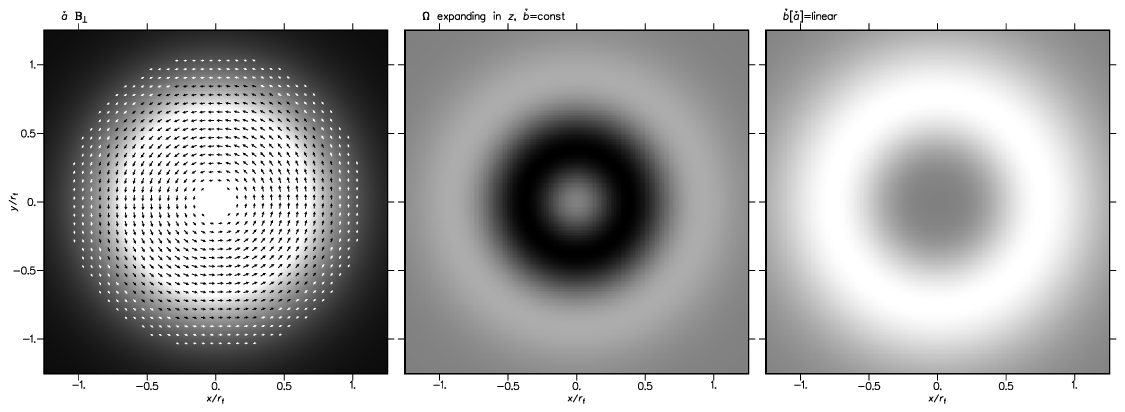}}
\caption{Cross section of a simply twisted flux tube for a radial Gaussian transverse
field function $\check{a}$ shown in shades of gray with the transverse magnetic field
$\bar{\bf{B}}_{\ssperp}$ overlayed (left panel).  Longitudinal perturbed forces for
different flux tube parameters are shown for a linearly expanding background field in $z$
into the plane of the figure (right two panels).}
\label{f:simpfl}
\end{figure*}

An azimuthally constant simply twisted flux tube that changes in radius along its length
is described by the dependence
\begin{equation}
\check{a}=\check{a}\left[\frac{r_0}{r_{\rm{f}}[z_1]}\right],
\label{e:sft0}
\end{equation}
with $r_0=(x_0^2+y_0^2)^{1/2}$ and the flux tube radius $r_{\rm{f}}[z_1]$ defined to
follow the flux tube expansion and contraction along background field lines, as in the
changing flux tube illustrated in Figure \ref{f:fluxtube}.  The radius $r_{\rm{f}}[z_1]$
is denoted a function of $z_1$, but limited nonuniform large-scale deviations in
$(x_1,y_1)$ are possible, though these are not necessarily strictly consistent with the
cylindrical geometry of the zeroth-order $(r_0,\phi_0)$ equilibrium.

With this transverse field function, the Lorentz force kernel in flux tube cylindrical
coordinates in a degenerate longitudinal $z$ axis from Eq.\ (\ref{e:cL0}) is written
\begin{equation}\begin{split}
\Lambda_0&=-r_{\rm{f}}^2\left(\frac{\partial^2\check{a}}{\partial r_0^2}+\frac{1}{r_0}\frac{\partial\check{a}}{\partial r_0}\right)\\
&=-\left(\frac{\partial^2\check{a}[\tilde{r}]}{\partial\tilde{r}^2}
+\frac{1}{\tilde{r}}\frac{\partial\check{a}[\tilde{r}]}{\partial\tilde{r}}\right),
\label{e:sft1}
\end{split}\end{equation}
introducing the dimensionless radial coordinate $\tilde{r}=r_0/r_{\rm{f}}[z_1]$ in the
second equality.  As with the current-sheet solutions, the $r_{\rm{f}}[z_1]$ dependency
introduced with the $\Lambda_0$ operator cancels out, leaving the resultant entirely a
function of $\check{a}$ and through it $\tilde{r}$ all along the length of the flux tube.
Any 1D functional form for the transverse $\check{a}[\tilde{r}]$ leaves a 1D residual
$\check{\Lambda}_0[\tilde{r}]$ and so represents an allowed solution. The longitudinal
field function $\check{b}$ can have an arbitrary dependence on $\tilde{r}$ too, since that
still gives ${\bm\nabla}_0\check{a}{\bm\times}{\bm\nabla}_0\check{b}=0$. The gas pressure
becomes determined by Eq.\ (\ref{e:PBdif0}) written in terms of the independent variable
$\tilde{r}$ instead of $\tilde{x}$.

Figure \ref{f:simpfl} illustrates a Gaussian-shaped simply twisted flux tube
$\check{a}[\tilde{r}]$ overlayed with the transverse magnetic field
$\bar{\bf{B}}_{\ssperp}=(\partial\check{a}/\partial y_0,-\partial\check{a}/\partial x_0)$
in the left panel, and the longitudinal perturbed force displayed in shades of gray about
zero for a linearly expanding basis vector or background field for constant and linear
polynomial field functions $\check{b}[\check{a}]$ in the right two panels, respectively.
In the simply twisted flux tube solutions in a uniformly expanding or contracting
background field, the global Lorentz force term ${\bf{L}}_{\rm{c}1}$ in Eq.\
(\ref{e:L1x2}) always vanishes. The longitudinal perturbed force tends to always be
dominated by the gas pressure gradient.  It is significantly negative (dark) or inwardly
directed for $\check{b}[\check{a}]$ constant, and either inwardly or outwardly directed
depending upon the choice of the $\check{b}[\check{a}]$ function. Though the middle panel
shows a longitudinal force negative (dark), opposite the direction of background field
expansion, its overall cross-sectional average is only a little negative.  With
$\check{b}[\check{a}]=0$ no longitudinal forces are produced in a uniformly expanding or
contracting background field. In an outer uniformly helically winding background field, no
net longitudinal force is produced like what is so important in the azimuthally varying
solutions described in the next Section \ref{ss:GStess}.

A simply twisted flux tube in an expanding background field off the photosphere with field
lines opening above to infinity can develop a net longitudinal upflow, but without
material sources above, downflows are not possible even where downward longitudinal forces
arise. In a closed background field with the flux tube expanding similarly near both ends,
flow directions conflict and a net steady flow is obviated.

Strictly the sign of velocity produced by a longitudinal force is not determined by the
steady force $({\bf{u}}{\bm\cdot}{\bm\nabla}){\bf{u}}$ in the total derivative
$D{\bf{u}}/Dt$ in the residual force Eq.\ (\ref{e:FFf0}), and so not directly fixed by the
sign of the longitudinal force like the sign of the time-varying velocity contribution.
However in any evolving scenario, the steady velocity will tend to follow the time-varying
component.

\subsection{Azimuthally Periodic Tessellated Flux Tube}
\label{ss:GStess}

There are no nontrivial GS equilibria for cylindrical flux tubes with purely azimuthal
variations $\check{a}[\phi_0]$, as dependencies on $r_0$ are introduced in the cylindrical
gradient in the operator $\Lambda_0$ that preclude a purely $\phi_0$ functional dependence
for $\check{a}$. The flux tube cylindrical transverse Lorentz force kernel for
$\check{a}[r_0,\phi_0]$ around the degenerate $z$ expands
\begin{equation}\begin{split}
\Lambda_0&=-r_{\rm{f}}^2\left(\frac{\partial^2\check{a}}{\partial r_0^2}+\frac{1}{r_0}\frac{\partial\check{a}}{\partial r_0}
+\frac{1}{r_0^2}\frac{\partial^2\check{a}}{\partial\phi_0^2}\right)\\
&=-\left(\frac{\partial^2\check{a}}{\partial\tilde{r}^2}+\frac{1}{\tilde{r}}\frac{\partial\check{a}}{\partial\tilde{r}}
+\frac{1}{\tilde{r}^2}\frac{\partial^2\check{a}}{\partial\tilde{\phi}^2}\right),
\label{e:ftrphi0}
\end{split}\end{equation}
introducing the normalized radial coordinate $\tilde{r}=r_0/r_{\rm{f}}[z_1]$ and shifting
azimuthal phase $\tilde{\phi}=\phi_0+\phi_{\rm{f}}[z_1]$ across the second equality. The
flux tube radius $r_{\rm{f}}[z_1]$ and helical winding phase $\phi_{\rm{f}}[z_1]$ along
the central basis vector $z_1$ may allow functional dependencies on $x_1$ and $y_1$ too.
They are defined to follow background field lines as elaborated in Appendix \ref{a:BF1}.

\begin{figure*}[htbp!]
\centering\noindent
\centerline{\includegraphics[width=0.6\textwidth]{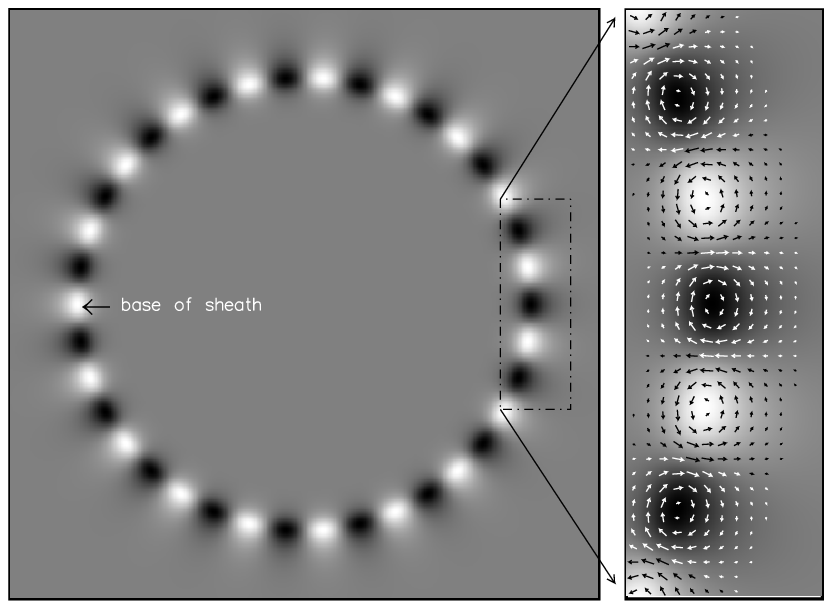}}
\caption{Azimuthally tessellated hybrid $\check{a}$ full 2D cross section (left), with
magnified portion showing 2D transverse field vectors (right).}
\label{f:tess}
\end{figure*}

\begin{figure*}[htbp!]
\centering\noindent
\centerline{\includegraphics[width=0.8\textwidth]{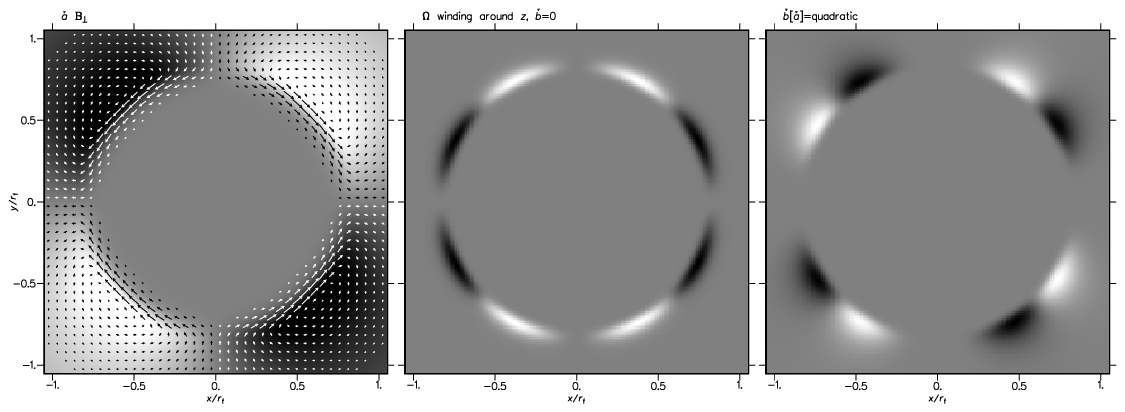}}
\caption{Azimuthally tessellated hybrid $\check{a}$ 2D cross section with transverse field
vectors overlayed (left panel), and longitudinal perturbed forces in a helical winding
background field for different flux tube field parameters (right two panels).}
\label{f:tessfl}
\end{figure*}

With the transverse field function $\check{a}$ 2D, it cannot substitute for a single
coordinate in the resultant $\Lambda_0=\check{\Lambda}_0[\check{a}]$ in Eq.\ (\ref{e:GS2})
to allow solutions with arbitrary 1D coordinate dependencies like those found with the 1D
current sheet and simply twisted flux tube solutions. The resultant
$\check{\Lambda}_0[\check{a}]$ must necessarily be a pure function of $\check{a}$, which
allows very few solution possibilities.  The governing differential equation
$\Lambda_0=\check{\Lambda}_0[\check{a}]$ in the linear case
$\check{\Lambda}_0[\check{a}]\propto\check{a}$, has the form of a Bessel equation in its
separated radial part. Its Bessel function solutions are of unlimited spatial extent so an
outer radial cutoff needs to be imposed.  The radial solutions are complex, representing a
changing phase with radius in a periodic azimuthal oscillation. It seems that such a
highly internally structured 2D pattern should not be able to reasonably match any
possible solar boundary condition, though the possibilities are not thoroughly explored
here. Nonlinear resultants $\check{\Lambda}_0[\check{a}]$ leave an undesirable solution
amplitude dependence on $\check{a}$ and do not simply scale up like what might be expected
for field evolving scenarios.

The differential equation $\Lambda_0=0$ appears to be the only one that can give relevant
solar solutions. It has the complex separable solution
$\check{a}[\tilde{r},\tilde{\phi}]=(\exp[i\tilde{\phi}]/\tilde{r})^n$ for a positive or
negative index $n$, which needs to be an integer to preserve azimuthal continuity.  As the
differential equation is linear, its real and imaginary solution parts alone or linear
combinations, that is arbitrarily azimuthally phase-shifted forms, are also solutions.

The positive index case $\check{a}=\sin[n\tilde{\phi}]/\tilde{r}^n$ decays smoothly with
increasing $\tilde{r}$, but has unphysical divergent behavior at the origin
$\tilde{r}\rightarrow0$.  A hybrid solution with an arbitrarily located sharp inner cutoff
defined by a conditioning central masking window remains well behaved
\begin{equation}
\check{a}=\check{a}_{\rm{f}}\ \frac{\sin[n\tilde{\phi}]}{\tilde{r}^{n}}\
\mathscr{w}[\tilde{r}-\tilde{r}_{\rm{i}}],
\label{e:ftrphi1}
\end{equation}
with the masking window $\mathscr{w}[\tilde{r}-\tilde{r}_{\rm{i}}]$ changing quickly from
0 to 1 around a fixed dimensionless radius $\tilde{r}_{\rm{i}}$, like a slightly broadened
Heaviside function. The masking window divides the solution into an interior domain with
the field function $\check{a}=0$ for $\tilde{r}<\tilde{r}_{\rm{i}}$, and an outer domain
with $\check{a}$ varying azimuthally periodically in a tessellation pattern, as
illustrated in Figure \ref{f:tess}.  The solution shows a remarkable resemblance to a
sunspot with its penumbra.  Outwardly directed penumbral filaments are undoubtedly slender
flux tubes in the outer sunspot annulus running parallel to the main sunspot axis seen
from above in a vertical line-of-sight projection as the sunspot rapidly expands and
spreads with height in the falling photospheric gas pressure.  The thickness of the outer
annulus or sheath is determined by the radial decay $1/\tilde{r}^n$. The radial and
azimuthal sizes of flux channels in the sheath are always about equal as long as $n$ is
reasonably large, $n\gtrsim10$. With smaller $n$ the tessellation pattern becomes
azimuthally elongated.

Solutions with different periods superpose, so deviations from a sinusoidal shape around a
given dominant period are possible with differing tile shapes being built up by adding
harmonic wavenumber overtones $n,2n,3n,\cdots$ without introducing slow azimuthal
variations with smaller wavenumbers ${<}n$. However higher wavenumbers form thinner radial
tiles so only limited deviations from a sinusoidal shape are actually possible.
Undoubtedly the main sinusoidal tessellation period $2\pi r_{\rm{f}}/n$ is determined by a
characteristic spatial scale of variation like a convection cell size where the flux tube
forms.

The freedom in the solution azimuthal phase might represent a slow azimuthal shifting
pattern along the background field or in time where temporal variations are allowed.  A
slow sunspot penumbral rotation in time is seen, but it is not very distinguishable from
an overall flux tube evolution in association with other spots or magnetic fields in the
activity complex (after \citealt{Kucera1982}).

Figure \ref{f:tess} illustrates the cross section for the tessellated equilibrium field
function $\check{a}$ from Eq.\ (\ref{e:ftrphi1}) for $n=19$, with the excerpted magnified
portion on the right showing the 2D transverse field $\bar{\bf{B}}_{\ssperp}$.  In
numerical examples as this figure, the sharpness of the edge of the masking window
$\mathscr{w}[\tilde{r}-\tilde{r}_{\rm{i}}]$ defines the domain over which the magnetic
field changes in the base of the outer tessellated annulus.  However the overall
appearance of the cross section is little changed even as the thickness of the masking
window is significantly varied.  As the masking window becomes discontinuous, its
derivative goes to infinity but only over a vanishingly thin base width like a delta
function. With the masking window turning on over a finite nonzero thickness, both the
transverse field function $\check{a}$ and transverse kernel $\Lambda_0$ operating on
$\check{a}$ become nonzero in that thin base.  The kernel $\Lambda_0$ quickly returns to
zero as the mask mostly turns on, while the field function $\check{a}$ remains nonzero
through the outer annulus.

As it is 2D, the longitudinal field function $\check{b}[\check{a}]$ must follow the
transverse field function $\check{a}[\tilde{r},\tilde{\phi}]$ in its spatial variations at
least in the outer tessellated annulus. As the transverse Lorentz force kernel
$\Lambda_0[\check{a}]$ vanishes, it plays no direct role in the GS equilibrium.  The gas
pressure contrast $\check{P}_0$ is balanced only by the longitudinal field function
$\check{b}$ in the GS Eq.\ (\ref{e:GS2}) or in Eq.\ (\ref{e:PBdif0}), but of course with
the functional dependence $\check{b}[\check{a}]$, variations in the gas pressure contrast
still need to be correlated with the transverse field function $\check{a}$.  If a single
function $\check{b}[\check{a}]$ applies in the interior too for
$\tilde{r}<\tilde{r}_{\rm{i}}$, then it needs to stay constant there.  Some solution
flexibility may be possible with $\check{b}$ in the interior varying separately, since
${\bm\nabla}_0\check{a}=0$ there, which always gives
${\bm\nabla}_0\check{a}{\bm\times}{\bm\nabla}_0\check{b}=0$, independent of the amplitude
or vector direction of ${\bm\nabla}_0\check{b}$.

Figure \ref{f:tessfl} shows the azimuthally tessellated hybrid transverse field function
$\check{a}$ from Eq.\ (\ref{e:ftrphi1}) with 2D transverse field vectors overlayed (left
panel), and the first-order perturbed longitudinal force from Eq.\ (\ref{e:L1x2}) depicted
in shades of gray centered around zero for a basis vector or background field slowly
winding around the $z$ axis (right two panels).  For the middle panel the parameters were
adjusted to give a longitudinal perturbed force due mainly to the Lorentz force.  For the
right panel, the field function $\check{b}[\check{a}]$ was taken to be a quadratic with
coefficients that give a longitudinal perturbed force dominated by the gas pressure
gradient.  The global background Lorentz force ${\bf{L}}_{\rm{c}1}$ term in Eq.\
(\ref{e:L1x2}) normally contributes to the perturbed longitudinal force too.  The global
background perturbed Lorentz force produces a cross-sectional pattern that qualitatively
resembles the other perturbed solutions.

Whatever the flux tube parameters or form of the changing background field, equal but
oppositely directed longitudinal forces are produced in adjacent channels within the outer
tessellated annulus, which can drive counter-streaming flows along field lines.  Flow
channels are shifted in azimuthal phase with respect to the magnetic transverse field
function $\check{a}$ as longitudinal forces involve spatial derivatives of
$\check{a}[\tilde{x},\tilde{y}]$. Net counter-directed longitudinal perturbed forces in
the outer tessellated annulus are produced in a background field helically winding in one
direction along the flux tube. In an expanding background field similar-looking cross
sections are obtained, but in a closed loop with its two ends expanding in the same way
off the photosphere, oppositely directed longitudinal forces are produced at the ends of
each flow channel, which will tend to negate each other.  The figures in this paper only
set forth characteristic forms that longitudinal forces may take without exploring in any
detail their parameter space.

A winding background field like what was used for the figure is nonpotential as discussed
in Appendix \ref{a:BF1}. Though the large-scale near surface solar coronal field has to be
close to potential, nonpotential effects may be introduced where equilibria are locally
distorted as by systematic large-scale surface flows.

\subsection{Model Comparisons}
\label{ss:models}

Different specific analytic solutions for isolated current-carrying fields in a rapidly
decreasing outer gas pressure not embedded in a background field have been explored in the
literature with interest in photospheric flux tubes or sunspots \citep{Lust+Schluter1954,
ParkerEN1974f, WilsonPR1977, LowBC1980d, Osherovich1982, HuWR1984, HuYQ1984,
GentFA+++2013, SenS+Mangalam2018}.  These various equilibria are radially symmetric
variants of GS solutions, which allow a varying spatial distribution in $r$ and $z$ with
the azimuthal $\phi$ direction kept degenerate with a basis axis
${\bm\Omega}={\bm\nabla}\phi$.  Analogous relations for isolated expanding photospheric
current sheets varying in the horizontal $x$ and vertical $z$ and constant in the
degenerate horizontal $y$ with ${\bm\Omega}={\bm\nabla}y$ are also developed
\citep{LowBC1975a}.

Flux tube GS cylindrical equilibria varying in $r$ and $z$ with their constant basis
vector chosen to be the azimuthal $\phi$ have analytic solutions that allow much faster
relative rates of vertical $z$ change than for the slender approximation studied here,
which is for embedded fields varying in $r$ and $\phi$ with their basis vectors oriented
in $z$ along the slowly changing large-scale background field.  Relatively large
${\gtrsim}10$ Mm flux tubes are certainly seen in solar active regions above a photosphere
with a gas pressure scale height that gets as small as $150$ km, but there may be inherent
stability limits in their rapid photospheric expansion and they may undergo significant
structural reformation there. Sunspots with penumbrae are by no means slender having radii
${>}10$ Mm too, but they appear to lose their identities quickly above the photospheric
base as their slender outer penumbral filaments are known to expand unevenly as interlaced
combs consisting of even filaments extending upward and odd filaments returning to the
photosphere again at the edge or outside the visible penumbra
(\citealt{ThomasJH+WeissNO2008} and references). The 3D tessellated flux tube GS
equilibrium developed here appears to be important for the formation of sunspots with
penumbrae {\it below} the photosphere in the convection zone where their basis vectors are
determined by the much slower rate of vertical gas pressure change seen there.

Slender non-force-free current-carrying fields with radii smaller or not much larger
anyway than the solar photospheric gas pressure scale height embedded in a larger rapidly
expanding outer potential field assemblage may form already as a composite equilibrium in
an existing background atmosphere in the convection zone or photosphere well below the
transition region height where the minimum atmosphere takes over. The composite
equilibrium allows a flexible magnetic field definition that may more easily accommodate
the mixed stochastic salt and pepper and weak background field that defines the lower
coronal-field boundary at least in quiet sun.  A larger potential field assemblage in a
surrounding field-free photosphere behaves like a potential flux tube, which can expand at
an arbitrarily rapid rate (e.g.\ see \citealt{Athay1981}), and the arrangement of slender
non-force-free embedded flux tubes within a near potential background field is like what
is seen in the corona above.  The triple pressure balance of a chromospheric composite
equilibrium consisting of a slender flux tube in a potential field assemblage in a field
free atmosphere is studied elsewhere in this series of papers.

\section{Solar Prominences}
\label{s:prom}

Solar prominences appear to be thicker embedded flux tubes, but still within the range of
slender sizes, with their overall radii $r_{\rm{f}}\simeq10{\rm\ Mm}<10\%H_{\rm{Bc}}$.
Counter-streaming motions are reported with speeds about 5--20 km/s running along the
prominence length \citep{Schmieder+Raadu+Wiik1991, Zirker+Engvold+Martin1998,
LinY+Engvold+Wiik2003, Parenti2014, Diercke+++2018}. If the prominence background field is
slowly winding along its length, flow-driving residual longitudinal perturbed forces
winding along background field lines may arise antialigned in successive flow channels in
the prominence outer annulus as in the tessellated-flux tube cross sections portrayed in
the right two panels of Figure \ref{f:tessfl}.

Longitudinal forces introduced with GS solution 3D deviations can be damped by turbulent,
viscous, or other dissipative effects, or give coherent steady flows in the local residual
force $\check{\bf{F}}$.  The viscous coefficient introduced with Eq.\ (\ref{e:FFf0}) has
the value
\begin{equation}
\mu=0.71\text{E}{-}16\ \left(\frac{T}{\text{K}}\right)^{5/2}\ \text{g/cm/s},
\label{e:mu0}
\end{equation}
for temperature $T=1.5\text{E}6$K and particle number density $n=1\text{E}6$/cm$^3$ like
inner coronal conditions within a solar radius for a fully ionized gas of nuclear charge
number 1.2 and mass number 1.6, which reasonably characterizes the average composition
of the solar atmosphere and corona.  The formula gives the ion viscosity as electrons
contribute negligibly and is good over a wide range of ion temperatures and densities
\citep{ChapmanS1954, ParkerEN1963}.  Even at the earth's orbital distance with
$T=6\text{E}4$K and $n=3$/cm$^3$, the leading coefficient only drops to
$0.66\text{E}{-}16$. \citet{ParkerEN1963} uses a slightly larger coefficient of
$1.2\text{E}{-}16$ for a fully ionized purely Hydrogenic gas with nuclear charge number 1
and mass number 1 and applies it to solar coronal and interplanetary temperatures and
densities.

The Reynolds number
\begin{equation}
{\rm{Re}}=\frac{\rho|{\bf{u}}_{\rm{f}}|r_{\rm{f}}}{\mu},
\label{e:mu1}
\end{equation}
compares the steady flow to viscosity terms in the equation of motion. For flux tubes in
the inner corona of temperature $T=1.5\text{E}6$K, number density $n=1\text{E}6$/cm$^3$,
mass density $\rho=mn$ with a mean particle mass for solar coronal ionization abundances
$m=0.60m_{\rm{p}}$ for $m_{\rm{p}}$ the proton mass, characteristic flow speed the local
sound speed $|{\bf{u}}_{\rm{f}}|=(\tfrac{5}{3}kT/m)^{1/2}=185$ km/s, flux tube radius
$r_{\rm{f}}=3$ Mm, and viscosity $\mu$ for charge number 1.2 and mass number 1.6, a
Reynolds number of ${\rm{Re}}=\text{E}{-}1.5$ is found, meaning viscous effects could be
important in slender coronal flux tubes.  Higher up around $10R_{\sun}$, with
$T=1.6\text{E}5$K, $n=1000$/cm$^3$, and $r_{\rm{f}}=7$ Mm, an even smaller Reynolds number
of ${\rm{Re}}=\text{E}{-}2.2$ is obtained.  The Reynolds number goes like
$nr_{\rm{f}}/T^2$ with height if internal flux tube velocities stay at the sound speed.
Coronal densities are observed to decrease like $n\propto1/R^2$ beyond about 10 solar
radii, temperatures like $T\propto1/R^{0.7\pm0.3}$ with the significant variance, and flux
tube radii to increase slowly like $r_{\rm{f}}\propto R^{0.4}$, which gives a Reynolds
number that tends to fall off as $R^{-0.2}$, only very little into the inner planetary
environment. If internal flux tube velocities stay constant with increasing Mach number
like is seen in coronal streams, then the Reynolds number goes like $nr_{\rm{f}}/T^{2.5}$
and increases very slowly with height like $R^{0.15}$.

Prominences show average temperatures that are relatively cool, around $T\simeq6990$K,
free-electron densities $n_{\rm{e}}=1.9\text{E}11$/cm$^3$, free-proton densities
$n_{\rm{p}}=3.6\text{E}11$/cm$^3$, and greatly enhanced neutral Hydrogen densities about
$n_{\rm{H}}=5.5\text{E}12$/cm$^3$, from visible emission-line observations
\citep{Landman1984}.  These give an estimate for the gas pressure on the high side but
within an order of magnitude or so of the average coronal ambient derived from white-light
intensity measurements.  The prominence could be force free on average with
$\check{P}=\check{P}_{\rm{c}}$ and $\check{b}=\check{b}_{\rm{c}}$ for the GS solution
$\check{\Lambda}_0[\check{a}]=0$ in Eq.\ (\ref{e:GS2}).  Since their average internal gas
pressure appears to be higher than that of the ambient, prominences could often be non
force free with their longitudinal field weaker than the ambient
$|\check{b}|<|\check{b}_{\rm{c}}|$ keeping the balance of Eq.\ (\ref{e:PBdif0}), but
inhomogeneous effects within the prominence flux tube can also lead to an overestimated
average gas pressure.  Force-free flux tube solutions still exhibit longitudinal perturbed
forces in a winding outer background field.

With the cool prominence temperature 6990K and higher mean particle mass
$m=0.96m_{\rm{p}}$, the local sound speed is around 10 km/s. The cooler prominence
interior is mostly Hydrogenic and only partially ionized, with a mean atomic number
${\simeq}1.2$ and mean atomic weight ${\simeq}1.6$ per free particle. For the cooler
prominence temperature 6990K with the ion number density approximated as the average of
electron and proton number densities $n_{\rm{f}}=2.34\text{E}11$/cm$^3$, the leading
coefficient in Eq.\ (\ref{e:mu0}) for the representative ion described there becomes
$1.7\text{E}{-}16$. Using the sound speed for the flow $|{\bf{u}}_{\rm{f}}|$, with a
density determined by the unionized Hydrogen content $\rho=mn_{\rm{H}}$, and a radius for
the flow channel of $r_{\rm{f}}=2$ Mm, a very large Reynolds number
${\rm{Re}}=\text{E}9.4$ is obtained, suggesting that viscous effects within prominences
are negligible, but flows may still be subject to turbulent dissipation.  The large
Reynolds number increase within prominences mainly reflects the high sensitivity of
viscosity to temperature.

\subsection{Prominence Pressure Balance}
\label{ss:promP}

The residual force $\check{\bf{F}}={\bf{F}}_{\rm{f}}/\overline{\bm\Omega}^2$ in Eq.\
(\ref{e:MHs5b0}) originating in Eq.\ (\ref{e:FFf0}) needs to be small compared to
transverse Lorentz forces in $\check{\bf{L}}$ in order to obtain the static
principal-order GS equilibrium solution.  However, with the relative ordering of the terms
as outlined in the Appendix of Ncor1, flows can still reach Alfv{\'e}n speeds if they are
smoothly accelerated by a perturbed embedded-field longitudinal force if it acts
coherently over a background field scale height, typical of prominence heights above the
photosphere.

An embedded-field internal temperature difference with the ambient produces a radial
buoyancy force from $\check{\bf{F}}$ in Eq.\ (\ref{e:FFf0}) with a vertical scale
characterized by the static pressure scale height $H_P$
\begin{equation}
\frac{\check{P}}{H_P}=\frac{mg\check{P}(T_{\rm{c}}-T)}{kTT_{\rm{c}}},
\quad\text{or}\quad
H_P=\frac{kTT_{\rm{c}}}{mg(T_{\rm{c}}-T)}.
\label{e:MHsxg1}
\end{equation}
Of course if embedded field temperatures are near those of the ambient with $T\simeq
T_{\rm{c}}$, then $H_P\rightarrow\infty$ and buoyancy effects are negligible.  For
the relatively cool prominence material of $T=6990$K, with $T_{\rm{c}}-T\simeq
T_{\rm{c}}$, $m=0.96m_{\rm{p}}$, and $g=g_{\sun}$ for near the solar photosphere, a very
small scale height $H_P=220$ km is obtained.

Magnetic pressure gradients in the embedded field boundary can only marginally balance
vertical buoyancy forces in the main horizontally directed portion of a cool prominence
flux tube.  The small scale height $H_P=220$ km is within the range of prominence
flow-channel thicknesses, which are reported to be mostly thinner than a megameter
\citep{Diercke+++2018}, and within the maximum scale of variation for the stable
prominence equilibrium of a high-density gas supported by a large-scale magnetic field
\citep{Kippenhahn+Schluter1957}. Where the scale of the buoyancy force gets as small as
that of equilibrium transverse magnetic forces, like the thickness of the flux tube
sidewalls, the flux tube will tend to destabilize from its normal GS equilibrium.  Field
lines dipping to near the photosphere out of the central flux tube axis, apparent as a
{\it hedgerow} typical in old quiescent prominences, may be evidence of such buoyancy
destabilization.

The Alfv{\'e}n speed is related to the sound speed.  In the outer ambient it is defined
\begin{equation}
\frac{\rho_{\rm{c}}u_{\rm{Ac}}^2}{2}=\frac{{\bf{B}}_{\rm{c}}^2}{8\pi}
=\frac{P_{\rm{c}}}{\beta_{\rm{c}}}=\frac{\rho_{\rm{c}}kT_{\rm{c}}}{\beta_{\rm{c}}m},
\label{e:uAlf0}
\end{equation}
using the coupling constraint across the second equality.  So the Alfv{\'e}n speed in the
outer ambient becomes $u_{\rm{Ac}}=((2/\beta_{\rm{c}})kT_{\rm{c}}/m)^{1/2}$, and with
$\beta_{\rm{c}}=1$ is only about 10\% bigger than the sound speed.

\section{Conclusions}
\label{s:conc}

Magnetic transverse-longitudinal field symmetry is generalized to 3D in compliance with
the structure invariance of an embedded field along the lines of a relatively slowly
expanding, contracting, or helically winding nonpotential background field.  The symmetric
embedded field is decomposed as usual into transverse and longitudinal fields each based
upon a degenerate universal coordinate or basis vector, but in 3D that basis vector is
equated with the background field itself. Then structure invariance necessitates that the
independent longitudinal and transverse fields of the embedded field must be consistently
mapped and separately conserved all along background field lines.  They change in
amplitude in proportion to the simultaneously conserved background field through
longitudinal and transverse field {\it functions} that stay constant all along background
field lines and specify the embedded-field fine-structure cross section. Field symmetry in
2D assumes the constancy of the transverse {\it flux} function in the degenerate
direction, but 2D is a special case, and in 3D the transverse flux function must vary in
proportion to the overall embedded-field cross-sectional size along background field
lines, which defines the constant transverse {\it field} function. Transverse-longitudinal
field symmetry, the form that more stable magnetic fields are believed to take, is an
equilibrium requirement of the embedded field superposition even in a relatively weak
background field.

Magnetic field Lorentz forces in an isolated slender embedded field act as a type of local
generator for the global ambient coronal equilibrium atmosphere outside them. The MHD
isotropic-pressure momentum equation is written with its locally varying internal embedded
field forces on its right side like the particular-solution driver in Green's function
analysis.  Factoring the purely globally varying background field pressure out of the
right side leaves the local Lorentz force normalized to properly represent magnetic forces
in the usual static internal cross-sectional GS equilibrium of the embedded field in
principal order.  The ambient forces on the left side reduce to a gas pressure gradient
multiplied by a purely globally varying scalar integrating factor containing all the
large-scale forces, as external flow, gravitational, and Lorentz.  With this arrangement,
the MHD equation separates with the global scalar integrating factor determined by the
background field pressure along the embedded field length. Forces due to the local
embedded current-carrying field become asymptotically zero away from its center, whereas
the continuous global forces naturally smoothly interpolate between embedded field
locations, staying consistent with solutions for other embedded fields arbitrarily placed
within the overall global environment.

The global relation reproduces the original MHD momentum equation in the large-scale
physical quantities alone without the embedded fields, but conditioned by the same
coupling constraint Eq.\ (\ref{e:PB}) for the minimum coronal atmosphere derived in the
earlier work using gas-magnetic pressure balance for a weak transverse or slowly twisting
field.  In the separated solution, the global relation with the coupling constraint
remains accurate even with a strong embedded transverse field.  The solution allows
arbitrary added physical processes in the MHD equilibrium, which may include flows,
dissipative effects, background magnetic field Lorentz forces, and conceivably as well,
cosmic ray and radiation pressures, all of interest in coronal studies.

The local principal-order static gas-magnetic force balance in a symmetric embedded field
takes the form of the well-known GS equation.  The GS equation exhibits three basic
solution forms relevant to astrophysical conditions:\ a current sheet, an azimuthally
constant `simply twisted' cylindrical flux tube, and a flux tube with a periodic azimuthal
tessellation in its outer annulus.  Like what was found with the direct pressure-coupling
argument from the previous work, the gas pressure contrast in its cross-sectional
distribution stays constant along the embedded field at least to within the most
significant principal perturbative order of the local relation.

Static embedded-field equilibrium solutions for principal order are obtained with their
coordinates mapped to follow the large-scale 3D changing background field.  The transverse
field function can take any well behaved 1D form across the thin axis of the current sheet
or in radius in the simply twisted flux tube. The 2D cylindrical flux tube equilibrium is
inherently very restricted in form and appears to exhibit only a single solution
applicable to solar conditions. With an imposed inner flux tube cutoff to avoid divergent
behavior at the origin $\tilde{r}=0$, that solution shows a periodic azimuthal
tessellation in an outer annulus, which resembles a sunspot with a penumbra consisting of
adjacent oppositely twisted flux tubes in the outer sunspot sheath aligned with the main
sunspot axis. Seen from above, in a vertical line-of-sight projection, penumbral flux
tubes appear radially directed out from the sunspot as it spreads with height in the
rapidly falling photospheric gas pressure just above the photospheric surface.

In the tessellated flux tube solution, the gas pressure contrast receives no contribution
from the transverse field, but is determined entirely by the longitudinal field. Still the
gas pressure contrast depends implicitly upon the transverse field since in 2D the
longitudinal field function has to be purely a function of the transverse field function.
In the 1D current sheet and simply twisted flux tube solutions, the longitudinal field
function can assume arbitrary 1D forms, but in the tessellated flux tube it becomes locked
to the 2D transverse field function at least in its tessellated outer annulus.

With the local relation in its principal order defined by the GS equation for the ideal of
purely static conditions in an exact 2D symmetric embedded field, higher-order deviations
are left that lead to perturbed forces.  Perturbed longitudinal Lorentz and gas pressure
gradient forces arise in a changing background field, which are associated only with
internal transverse field variations and disappear in the outer ambient. Longitudinal
force perturbations are small but well matched to the velocity forcing term and appear to
be little offset by an added nonsymmetric field component.  Acting coherently over a scale
height of the background field they can still accelerate flows to Alfv{\'e}n or sound
speeds. Perturbed forces give field-aligned flows within a current sheet or simply twisted
flux tube distributed over their cross sections depending upon the solution parameters and
background field change.  Flow solutions in an expanding embedded field are most relevant
where the field extends outward radially indefinitely, as conflicting flow directions
arise in a closed loop similarly expanding at both ends off the photosphere. In a slowly
winding background field, the tessellated flux tube exhibits oppositely directed
longitudinal forces in successive outer channels displaced in azimuth with respect to the
transverse field tessellation pattern with zero total cross-sectional area average, which
can drive counter-streaming flows. Viscous effects are of marginal importance in slender
coronal flux tubes and become insignificant in the cooler solar prominence interior.

Solar prominences give a well observed example of fairly large-diameter embedded coronal
flux tubes, though they are still formally slender having diameters much less than the
background field scale height. Prominence observations show counter-streaming motions
distributed over their cross sections, which may be slowly winding around the central
prominence axis along its length.  The counter-streaming flows appear spatially
distributed over the prominence cross section with sound-speed amplitudes consistent with
flow-driving longitudinal embedded-field force perturbations.  The flows must be carrying
relatively cool dense gas in the outer channels of the main prominence flux tube from a
photospheric or chromospheric height of origin to coronal heights and then returning the
gas to the chromosphere or photosphere again at the other end of the prominence.  However
radial buoyancy forces due to the relatively cool observed prominence temperatures can
give spatial variations in the prominence flux tube boundary in its horizontally lying
portion at the minimum of the allowed range for perturbations, which can lead to a
marginally stable equilibrium. Some instability may be in evidence as a deviation from
equilibrium taking the form of very slender flux tubes repeatedly dipping vertically to
the photosphere out of the main prominence flux tube like the hedgerow often seen with old
quiescent prominences.

\onecolumngrid
\appendix

\section{Computation of Longitudinal Perturbed Forces}
\label{a:BF1}

The first-order perturbed Lorentz force interior function with the gas pressure gradient
along field lines ${\bf{B}}{\bm\cdot}(\check{\bf{L}}_1-{\bm\nabla}_1\check{P}_0)$ from
Eq.\ (\ref{e:L1x2}), with the symmetric magnetic field from Eq.\ (\ref{e:epsB2}) and the
global Lorentz force from Eq.\ (\ref{e:Lc0}) substituted, is expanded in Cartesian
coordinates by symbolic processing and evaluated numerically for various basis vectors and
sample fields like those shown in cross section in Figures \ref{f:csfl}, \ref{f:simpfl},
and \ref{f:tessfl}. The field function $\check{b}$ is taken to be a polynomial in
$\check{a}$, with the DC term the background outer ambient value $\check{b}_{\rm{c}}$ for
$\check{a}\rightarrow0$. The pressure $\check{P}_0$ is defined by Eq.\ (\ref{e:PBdif0})
with $\check{P}_{\rm{c}}=\beta_{\rm{c}}\check{b}_{\rm{c}}^2/(8\pi)$ from Eq.\
(\ref{e:Pcom}).

The functional dependencies for the three GS solutions from Section \ref{s:GS} are written
in terms of zeroth-order Cartesian coordinates $(x_0,y_0)$ covering the 2D cross section
of the embedded field. The current-sheet field from Eq.\ (\ref{e:cs0}) is
$\check{a}[x_0/r_{\rm{f}}[z_1]]$ with $r_{\rm{f}}[z_1]$ its half thickness, and the
flux tube fields are $\check{a}[\tilde{r},\tilde{\phi}]$ from Eqs. (\ref{e:sft0}) and
(\ref{e:ftrphi1}) with
\begin{equation}
\tilde{r}=\frac{(x_0^2+y_0^2)^{1/2}}{r_{\rm{f}}},\quad
\tilde{\phi}=\atan2[y_0,x_0]+\phi_{\rm{f}},
\end{equation}
using the two component $\atan2[y_0,x_0]=\pm\atan[y_0/x_0]$ in the computation since it
ranges over the full $2\pi$ domain. The operators are defined
${\bm\nabla}_0=(\partial/\partial x_0,\partial/\partial y_0,\partial/\partial z_0)$, and
${\bm\nabla}_1=(\partial/\partial x_1,\partial/\partial y_1,\partial/\partial z_1)$. The
central basis vector is written $\overline{\bm\Omega}={\bm\Omega}|_{x_1=y_1=0}$.

The current-sheet half thickness or flux-tube radius has the functional dependence
$r_{\rm{f}}[x_1,y_1,z_1]$ and the flux tube azimuthal phase $\phi_{\rm{f}}[x_1,y_1,z_1]$
like the basis vector ${\bm\Omega}[x_1,y_1,z_1]$. They are slowly varying functions most
importantly of position $z_1$ along the central basis vector. The embedded field scale
follows the expansion and contraction of the basis vector defined as its scale height
\begin{equation}
\frac{\partial\ln r_{\rm{f}}}{\partial z_1}=\frac{1}{H_{\Omega z}}=
-\frac{1}{\Omega_z}\frac{\partial\Omega_z}{\partial z_1},
\label{e:rf}
\end{equation}
for $H_{\Omega z}$ the local scale height of the $z$ component of the basis vector
${\bm\Omega}$. The derivative $\partial r_{\rm{f}}/\partial z_1$ is opposite in sign to
$\partial \Omega_z/\partial z_1$ since $r_{\rm{f}}$ appears in the denominator of the
field argument making $r_{\rm{f}}$ {\it increase} in the $z_1$ direction of expansion of
the magnetic field as $\Omega_z$ {\it decreases}.  The azimuthal offset must follow the
basis vector ${\bm\Omega}$ lines as they point in $(\phi,z)$ winding around the $z$ axis
\begin{equation}
\frac{\partial\phi_{\rm{f}}}{\partial z_1}=\frac{1}{H_{\Omega\phi}}=\frac{1}{\Omega_z}\frac{\partial\Omega_{\phi}}{\partial r_1}.
\label{e:phif}
\end{equation}

For the figures, the longitudinal force from Eq.\ (\ref{e:L1x2}) is evaluated numerically
over the cross section of the embedded field $x_0=x_1$ and $y_0=y_1$ at a given reference
location $z_0=z_1=z_{\rm{ref}}$, taking $\partial r_{\rm{f}}/\partial z_1|_{z_{\rm{ref}}}$
from Eq.\ (\ref{e:rf}) and $r_{\rm{f}}[z_{\rm{ref}}]=1$, with
$\partial\phi_{\rm{f}}/\partial z_1|_{z_{\rm{ref}}}$ from Eq.\ (\ref{e:phif}) and
$\phi_{\rm{f}}[z_{\rm{ref}}]=0$.  The coordinates $(x_0,y_0)$ and $(x_1,y_1,z_1)$ keep the
units of the current-sheet half thickness or flux-tube radius at the reference location.
No derivatives of $r_{\rm{f}}[z_1]$ or $\phi_{\rm{f}}[z_1]$ beyond the first occur as
${\bm\nabla}_1$ acts only once in each term of the first-order longitudinal perturbation
${\bf{B}}_0{\bm\cdot}(\check{\bf{L}}_1-{\bm\nabla}_1P_0)$ in Eq.\ (\ref{e:L1x2}).

A variety of algebraic forms for the basis vector were tested, satisfying the solenoidal
continuity condition ${\bm\nabla}_1{\bm\cdot}{\bm\Omega}=0$, with those used in the
figures written out here.  A current-sheet basis vector with a $z$ expansion and
contraction in a large-scale $y$ ripple was used for Figure \ref{f:csfl}
\begin{equation}
{\bm\Omega}=\left(\frac{x_1}{r_{\rm{f}}}\cos\left[\frac{y_1}{y_{\rm{per}}}\right],0,c_z-\frac{z_1}{r_{\rm{f}}}\cos\left[\frac{y_1}{y_{\rm{per}}}\right]\right),
\label{e:yrip}
\end{equation}
in Cartesian coordinates $(x_1,y_1,z_1)$, with $r_{\rm{f}}$ a characteristic scale for the
embedded field and a dimensionless constant $c_z$. A ripple of period $y_{\rm{per}}=\pi
r_{\rm{f}}$ was used for the figure.  That gives a scale of variation that is not much
larger than $r_{\rm{f}}$ and only marginally conforms to the requirement that changes in
$(x_1,y_1,z_1)$ need to be slow compared to $(x_0,y_0)$.  The small $y_{\rm{per}}$ scale
was chosen for demonstrating a visible change within the small domain of the figure.
Though required for solution separation, for the computation, the actual coordinate scales
of ${\bm\nabla}_1$ compared to ${\bm\nabla}_0$ do not affect the appearance of the
first-order perturbed results. A skewed basis vector analogous to a winding in the
current-sheet Cartesian geometry was also tested. It has a $y$ component for positive $x$
and the opposite for negative $x$ in a uniform $z$, but gives no longitudinal perturbed
forces.

The radially expanding solenoidal basis vector used for the flux tube solution in Figure
\ref{f:simpfl} is expressed
\begin{equation}
{\bm\Omega}=\left(c_0\frac{z_1}{r_1}+c_1\frac{r_1}{r_{\rm{f}}}+c_2\frac{z_1}{r_{\rm{f}}},0,
c_z-2c_1\frac{z_1}{r_{\rm{f}}}-c_2\frac{z_1^2}{2r_{\rm{f}}r_1}\right),
\label{e:rsym}
\end{equation}
in cylindrical coordinates $(r_1,\phi_1,z_1)$.  Both linearly expanding fields with
$c_1>0$, and $c_2=0$, and quadratically expanding fields with $c_1=0$ and $c_2>0$ exhibit
increasing amplitudes in radius $r_1$ for $c_0=0$.  For Figure \ref{f:tessfl}, the
solenoidal slowly winding basis vector was defined
\begin{equation}
{\bm\Omega}=\left(0,\frac{r_1}{r_{\rm{f}}},c_0\right),
\label{e:wind}
\end{equation}
in cylindrical coordinates. None of the basis vectors ${\bm\Omega}$ used in the figures
were curl free or potential fields, although it is not necessary that they be nonpotential
in order to obtain a nonvanishing longitudinal force. The illustrated examples are
convenient and are reasonably representative of a variety of other basis-vector forms
tested in this work.

Cylindrical vectors are always converted to Cartesian in the evaluation of expressions
using standard identities, written out for reference
\begin{equation}\begin{split}
&\hat{\bf{e}}_{r}={\bm\nabla}r=\frac{\partial r}{\partial x}{\bm\nabla}x+\frac{\partial r}{\partial y}{\bm\nabla}y
=\frac{x}{r}\hat{\bf{e}}_{x}+\frac{y}{r}\hat{\bf{e}}_{y},\ \ \text{and}\\
&\hat{\bf{e}}_{\phi}=r{\bm\nabla}\phi=r\frac{\partial\phi}{\partial x}{\bm\nabla}x+r\frac{\partial\phi}{\partial y}{\bm\nabla}y
=-\frac{y}{r}\hat{\bf{e}}_{x}+\frac{x}{r}\hat{\bf{e}}_{y},
\label{e:cyldef0}
\end{split}\end{equation}
using $r=(x^2+y)^{1/2}$ and $\phi=\atan[y,x]$, or the other way
\begin{equation}\begin{split}
&\hat{\bf{e}}_{x}={\bm\nabla}x=\frac{\partial x}{\partial r}{\bm\nabla}r+\frac{\partial x}{\partial\phi}{\bm\nabla}\phi
=\frac{x}{r}\hat{\bf{e}}_{r}-\frac{y}{r}\hat{\bf{e}}_{\phi},\ \ \text{and}\\
&\hat{\bf{e}}_{y}={\bm\nabla}y=\frac{\partial y}{\partial r}{\bm\nabla}r+\frac{\partial y}{\partial\phi}{\bm\nabla}\phi
=\frac{y}{r}\hat{\bf{e}}_{r}+\frac{x}{r}\hat{\bf{e}}_{\phi},
\label{e:cyldef1}
\end{split}\end{equation}
with $x=r\cos[\phi]$ and $y=r\sin[\phi]$.

\twocolumngrid
\bibliographystyle{apsdrft}
\bibliography{mhd}

@STRING{aap = "Astron.\ Astrophys."}

@STRING{apj = "Astrophys.\ J."}

@STRING{chinaa = "Chin.\ Astron.\ Astrophys."}

@STRING{mnras = "Mon.\ Not.\ R.\ Astron.\ Soc."}

@STRING{nat = "Nature"}

@STRING{solphys = "Solar Phys."}

@STRING{zap = "Z.\ Astrophys."}

@ARTICLE{Athay1981,
AUTHOR={{Athay}, R.~G.},
TITLE="{Chromosphere-Corona Transition Region Models with Magnetic Field and Fluid Flow}",
JOURNAL=apj,
YEAR=1981,
MONTH=oct,
VOLUME=249,
PAGES={340-348},
DOI={10.1086/159292},
ADSURL={http://adsabs.harvard.edu/abs/1981ApJ...249..340A}
}

@BOOK{Biskamp1993,
AUTHOR={{Biskamp}, D.},
TITLE="{Nonlinear Magnetohydrodynamics}",
PUBLISHER={Cambridge Monographs on Plasma Physics, Cambridge University Press},
ADDRESS={Cambridge [England]; New York, NY},
YEAR=1993,
ADSURL={http://adsabs.harvard.edu/abs/1993noma.book.....B}
}

@ARTICLE{ChapmanS1954,
AUTHOR={{Chapman}, Sydney},
TITLE="{The Viscosity and Thermal Conductivity of a Completely Ionized Gas.}",
JOURNAL=apj,
YEAR=1954,
MONTH=jul,
VOLUME={120},
PAGES={151},
DOI={10.1086/145890},
ADSURL={https://ui.adsabs.harvard.edu/abs/1954ApJ...120..151C}
}

@ARTICLE{ChewGF+Goldberger+LowFE1956,
AUTHOR={{Chew}, G.~F. and {Goldberger}, M.~L. and {Low}, F.~E.},
TITLE="{The Boltzmann Equation and the One-Fluid Hydromagnetic Equations in the Absence of
Particle Collisions}",
JOURNAL={Proceedings of the Royal Society of London Series A},
YEAR="1956",
MONTH="Jul",
VOLUME={236},
NUMBER={1204},
PAGES={112-118},
DOI={10.1098/rspa.1956.0116},
ADSURL={https://ui.adsabs.harvard.edu/abs/1956RSPSA.236..112C}
}

@ARTICLE{Comfort+++1979,
AUTHOR={{Comfort}, R.~H. and {Tandberg-Hanssen}, E. and {Wu}, S.~T.},
TITLE="{Non-force-free Solar Magnetic Fields in Magnetohydrostatic Equilibrium}",
JOURNAL=apj,
YEAR=1979,
MONTH=aug,
VOLUME=231,
PAGES={927-944},
DOI={10.1086/157256},
ADSURL={http://adsabs.harvard.edu/abs/1979ApJ...231..927C}
}

@ARTICLE{Diercke+++2018,
AUTHOR={{Diercke}, A. and {Kuckein}, C. and {Verma}, M. and {Denker}, C.},
TITLE="{Counter-Streaming Flows in a Giant Quiet-Sun Filament Observed in the Extreme
Ultraviolet}",
JOURNAL=aap,
YEAR=2018,
MONTH=mar,
VOLUME={611},
EID={A64},
PAGES={A64},
DOI={10.1051/0004-6361/201730536},
ARCHIVEPREFIX={arXiv},
EPRINT={1801.01036},
PRIMARYCLASS={astro-ph.SR},
ADSURL={https://ui.adsabs.harvard.edu/abs/2018A&A...611A..64D}
}

@ARTICLE{Dungey1953a,
AUTHOR={{Dungey}, J.~W.},
TITLE="{A Family of Solutions of the Magneto-Hydrostatic Problem in a Conducting
Atmosphere in a Gravitational Field}",
JOURNAL=mnras,
YEAR=1953,
VOLUME=113,
PAGES={180-187},
DOI={10.1093/mnras/113.2.180},
ADSURL={http://adsabs.harvard.edu/abs/1953MNRAS.113..180D}
}

@ARTICLE{Edenstrasser1980a,
AUTHOR={{Edenstrasser}, J.~W.},
TITLE="{Unified treatment of symmetric MHD equilibria}",
JOURNAL={Journal of Plasma Physics},
YEAR="1980",
MONTH="Oct",
VOLUME={24},
NUMBER={2},
PAGES={299-313},
DOI={10.1017/S0022377800022844},
ADSURL={https://ui.adsabs.harvard.edu/abs/1980JPlPh..24..299E}
}

@BOOK{Freidberg1987,
AUTHOR={{Freidberg}, J.~P.},
TITLE={Ideal Magnetohydrodynamics},
BOOKTITLE={Modern Perspectives in Energy},
YEAR={1987},
PUBLISHER={Plenum Press},
ADDRESS={New York, London},
DOI={10.1103/RevModPhys.54.801},
ADSURL={http://adsabs.harvard.edu/abs/1982RvMP...54..801F}
}

@ARTICLE{GentFA+++2013,
AUTHOR={{Gent}, F.~A. and {Fedun}, V. and {Mumford}, S.~J. and {Erd{\'e}lyi}, R.},
TITLE="{Magnetohydrostatic equilibrium - I. Three-dimensional open magnetic flux tube in
the stratified solar atmosphere}",
JOURNAL=mnras,
YEAR=2013,
MONTH=oct,
VOLUME={435},
NUMBER={1},
PAGES={689-697},
DOI={10.1093/mnras/stt1328},
ARCHIVEPREFIX={arXiv},
EPRINT={1305.4788},
PRIMARYCLASS={astro-ph.SR},
ADSURL={https://ui.adsabs.harvard.edu/abs/2013MNRAS.435..689G}
}

@INPROCEEDINGS{Grad+Rubin1958,
AUTHOR={{Grad}, H. and {Rubin}, H.},
TITLE="{Hydromagnetic Equilibria and Force-Free Fields}",
BOOKTITLE={2nd IAEA UN Conf. on the Peaceful uses of Atomic Energy},
YEAR="1958",
PAGES={190-197},
VOLUME=31,
ADDRESS="Vienna"}

@ARTICLE{Grad1967,
AUTHOR={{Grad}, H.},
TITLE="{Toroidal Containment of a Plasma}",
JOURNAL={Physics of Fluids},
YEAR=1967,
MONTH=jan,
VOLUME=10,
PAGES={137-154},
DOI={10.1063/1.1761965},
ADSURL={http://adsabs.harvard.edu/abs/1967PhFl...10..137G}
}

@ARTICLE{Grad1985,
AUTHOR={{Grad}, H.},
TITLE="{Theory and Applications of the Nonexistence of Simple Toroidal Plasma
Equilibrium}",
JOURNAL="{International Journal of Fusion Energy}",
YEAR=1985,
MONTH=apr,
VOLUME=3,
PAGES={33-46}
}

@ARTICLE{HuWR1984,
AUTHOR={{Hu}, W. R.},
TITLE={The Mean Evershed Flow},
JOURNAL=chinaa,
YEAR=1984,
VOLUME=8,
PAGES={194-200},
DOI={10.1016/0275-1062(84)90022-5},
ADSURL={http://adsabs.harvard.edu/abs/1984ChA%26A...8..194H}
}

@ARTICLE{HuYQ1984,
AUTHOR={{Hu}, Y. Q.},
TITLE={The Filamentary Structure in Sunspots},
JOURNAL=chinaa,
YEAR=1984,
VOLUME=8,
PAGES={41-46},
DOI={10.1016/0275-1062(84)90008-0},
ADSURL={https://ui.adsabs.harvard.edu/abs/1984ChA&A...8...41H}
}

@ARTICLE{Kippenhahn+Schluter1957,
AUTHOR={{Kippenhahn}, R. and {Schl{\"u}ter}, A.},
TITLE="{Eine Theorie der solaren Filamente. Mit 7 Textabbildungen}",
JOURNAL=zap,
YEAR=1957,
VOLUME=43,
PAGES={36-62},
ADSURL={http://adsabs.harvard.edu/abs/1957ZA.....43...36K}
}

@ARTICLE{Kucera1982,
AUTHOR={{Kucera}, A.},
TITLE="{Irregular Rotation of the Main Sunspot in Active Region Hale 17 570 of 5-13 April
1981}",
JOURNAL={Bulletin of the Astronomical Institutes of Czechoslovakia},
YEAR=1982,
MONTH=dec,
VOLUME={33},
PAGES={345-349},
ADSURL={https://ui.adsabs.harvard.edu/abs/1982BAICz..33..345K}
}

@BOOK{Landau+Lifshitz-v8,
AUTHOR="L. D. Landau and E. M. Lifshitz and L. P. Pitaevski{\u i}",
TITLE="Electrodynamics of Continuous Media, Course in Theoretical Physics, Vol. 8, 2nd
Edition",
PUBLISHER="Pergamon Press",
YEAR="1984",
ADDRESS="Oxford",
CARDCAT="QC661 L2413",
ISBN="0-08-030276-9",
ADSURL={http://adsabs.harvard.edu/abs/1960ecm..book.....L}
}

@ARTICLE{Landman1984,
AUTHOR={{Landman}, D.~A.},
TITLE="{Physical Conditions in the Cool Parts of Prominences. II - The MG Triplet Lines}",
JOURNAL=apj,
YEAR=1984,
MONTH=apr,
VOLUME={279},
PAGES={438-445},
DOI={10.1086/161906},
ADSURL={https://ui.adsabs.harvard.edu/abs/1984ApJ...279..438L}
}

@ARTICLE{LinY+Engvold+Wiik2003,
AUTHOR={{Lin}, Y. and {Engvold}, O.~R. and {Wiik}, J.~E.},
TITLE="{Counterstreaming in a Large Polar Crown Filament}",
JOURNAL=solphys,
YEAR=2003,
MONTH=sep,
VOLUME=216,
PAGES={109-120},
DOI={10.1023/A:1026150809598},
ADSURL={http://adsabs.harvard.edu/abs/2003SoPh..216..109L}
}

@ARTICLE{LowBC1975a,
AUTHOR={{Low}, B.~C.},
TITLE="{Nonisothermal Magnetostatic Equlibria in a Uniform Gravity Field. I. Mathematical
Formulation.}",
JOURNAL=apj,
YEAR=1975,
MONTH=apr,
VOLUME={197},
PAGES={251-255},
DOI={10.1086/153508},
ADSURL={https://ui.adsabs.harvard.edu/abs/1975ApJ...197..251L}
}

@ARTICLE{LowBC1980a,
AUTHOR={{Low}, B.~C.},
TITLE="{On Magnetostatic Equilibrium in a Stratified Atmosphere}",
JOURNAL=solphys,
YEAR=1980,
MONTH=feb,
VOLUME={65},
NUMBER={1},
PAGES={147-165},
DOI={10.1007/BF00151389},
ADSURL={https://ui.adsabs.harvard.edu/abs/1980SoPh...65..147L}
}

@ARTICLE{LowBC1980d,
AUTHOR={{Low}, B.~C.},
TITLE="{Exact Static Equilibrium of Vertically Oriented Magnetic Flux Tubes: 1. the
Schluter-Temesvary Sunspot}",
JOURNAL=solphys,
YEAR=1980,
MONTH=aug,
VOLUME={67},
NUMBER={1},
PAGES={57-77},
DOI={10.1007/BF00146682},
ADSURL={https://ui.adsabs.harvard.edu/abs/1980SoPh...67...57L}
}

@ARTICLE{Lust+Schluter1954,
AUTHOR={{L{\"u}st}, R. and {Schl{\"u}ter}, A.},
TITLE="{Kraftfreie Magnetfelder. Mit 4 Textabbildungen}",
JOURNAL=zap,
YEAR=1954,
MONTH=jan,
VOLUME={34},
PAGES={263-282},
ADSURL={https://ui.adsabs.harvard.edu/abs/1954ZA.....34..263L}
}

@ARTICLE{Lust+Schluter1957,
AUTHOR={{L{\"u}st}, R. and {Schl{\"u}ter}, A.},
TITLE="{Axialsymmetrische magnetohydrodynamische Gleichrewichtskonfigurationen}",
JOURNAL={Zeitschrift Naturforschung Teil A},
YEAR=1957,
MONTH=oct,
VOLUME={12},
NUMBER={10},
PAGES={850-854},
DOI={10.1515/zna-1957-1014},
ADSURL={https://ui.adsabs.harvard.edu/abs/1957ZNatA..12..850L}
}

@INPROCEEDINGS{Menzel+Doherty1963,
AUTHOR={{Menzel}, D.~H. and {Doherty}, L.},
TITLE="{Magnetohydrostatic Models of the Solar Corona.}",
BOOKTITLE={The Solar Corona},
YEAR=1963,
SERIES={IAU Symposium},
VOLUME=16,
EDITOR={{Evans}, J.~W.},
PAGES={307-314},
ADSURL={http://adsabs.harvard.edu/abs/1963IAUS...16..307M}
}

@ARTICLE{November+Koutchmy1996_NK96,
AUTHOR={{November}, L.~J. and {Koutchmy}, S.},
TITLE="{{\rm{NK96}}, White-Light Coronal Dark Threads and Density Fine Structure}",
JOURNAL=apj,
YEAR=1996,
MONTH=jul,
VOLUME=466,
PAGES={512--528},
DOI={10.1086/177528},
ADSURL={https://ui.adsabs.harvard.edu/abs/1996ApJ...466..512N}
}

@ARTICLE{November2004_N04,
AUTHOR={{November}, L.~J.},
TITLE="{{\rm{N04}}, Magnetohydrostatic (MHS) atmospheres}",
JOURNAL=aap,
EPRINT={astro-ph/0304486},
YEAR=2004,
MONTH=apr,
VOLUME=417,
PAGES={333-340},
DOI={10.1051/0004-6361:20031776},
ADSURL={https://ui.adsabs.harvard.edu/abs/2004A%26A...417..333N}
}

@ARTICLE{November2026a_Ncor1,
AUTHOR={{November}, L.~J.},
TITLE="{{\rm{Ncor1}}, The Astrophysical Corona as the Minimum Atmosphere Surrounding Embedded
Non-Force-Free Flux Tubes}",
JOURNAL={arXiv e-prints},
ARCHIVEPREFIX="arXiv",
EPRINT={1903.09993},
PAGES={1903.09993},
PRIMARYCLASS="astro-ph.SR",
YEAR=2026,
MONTH=mar,
ADSURL={https://ui.adsabs.harvard.edu/abs/2019arXiv190309993N}
}

@ARTICLE{Osherovich1982,
AUTHOR={{Osherovich}, V.~A.},
TITLE="{A New Magneto-Hydrostatic Theory of Sunspots}",
JOURNAL=solphys,
YEAR=1982,
MONTH=apr,
VOLUME={77},
NUMBER={1-2},
PAGES={63-68},
DOI={10.1007/BF00156095},
ADSURL={https://ui.adsabs.harvard.edu/abs/1982SoPh...77...63O}
}

@ARTICLE{Parenti2014,
AUTHOR={{Parenti}, Susanna},
TITLE="{Solar Prominences: Observations}",
JOURNAL={Living Reviews in Solar Physics},
YEAR=2014,
MONTH=mar,
VOLUME={11},
NUMBER={1},
EID={1},
PAGES={1},
DOI={10.12942/lrsp-2014-1},
ADSURL={https://ui.adsabs.harvard.edu/abs/2014LRSP...11....1P}
}

@BOOK{ParkerEN1963,
AUTHOR="E. N. Parker",
TITLE="{Interplanetary Dynamical Process}",
YEAR=1963,
PUBLISHER="{Interscience Monographs and Texts in Physics and Astronomy Volume VIII}",
ADDRESS="New York, London"}

@ARTICLE{ParkerEN1972,
AUTHOR={{Parker}, E.~N.},
TITLE="{Topological Dissipation and the Small-Scale Fields in Turbulent Gases}",
JOURNAL=apj,
YEAR=1972,
MONTH=jun,
VOLUME=174,
PAGES={499-510},
DOI={10.1086/151512},
ADSURL={http://adsabs.harvard.edu/abs/1972ApJ...174..499P}
}

@ARTICLE{ParkerEN1974f,
AUTHOR={{Parker}, E.~N.},
TITLE="{The Dynamical Properties of Twisted Ropes of Magnetic Field and the Vigor of New
Active Regions on the Sun}",
JOURNAL=apj,
YEAR=1974,
MONTH=jul,
VOLUME=191,
PAGES={245-254},
DOI={10.1086/152961},
ADSURL={http://adsabs.harvard.edu/abs/1974ApJ...191..245P}
}

@ARTICLE{Pneuman+KoppRA1971a,
AUTHOR={{Pneuman}, G.~W. and {Kopp}, Roger A.},
TITLE="{Gas-Magnetic Field Interactions in the Solar Corona}",
JOURNAL=solphys,
YEAR="1971",
MONTH="Jun",
VOLUME={18},
NUMBER={2},
PAGES={258-270},
DOI={10.1007/BF00145940},
ADSURL={https://ui.adsabs.harvard.edu/abs/1971SoPh...18..258P}
}

@ARTICLE{Priest1985,
AUTHOR={{Priest}, E.~R.},
TITLE="{The magnetohydrodynamics of current sheets}",
JOURNAL={Reports on Progress in Physics},
YEAR=1985,
MONTH=jul,
VOLUME=48,
PAGES={955-1090},
DOI={10.1088/0034-4885/48/7/002},
ADSURL={http://adsabs.harvard.edu/abs/1985RPPh...48..955P}
}

@ARTICLE{Riyopoulos+Bondeson+Montgomery1982,
AUTHOR={{Riyopoulos}, S. and {Bondeson}, A. and {Montgomery}, D.},
TITLE="{Relaxation toward states of minimum energy in a compact torus}",
JOURNAL={Physics of Fluids},
YEAR="1982",
MONTH="Jan",
VOLUME={25},
NUMBER={1},
PAGES={107-115},
DOI={10.1063/1.863609},
ADSURL={https://ui.adsabs.harvard.edu/abs/1982PhFl...25..107R}
}

@ARTICLE{Schmieder+Raadu+Wiik1991,
AUTHOR={{Schmieder}, B. and {Raadu}, M.~A. and {Wiik}, J.~E.},
TITLE="{Fine structure of solar filaments. II - Dynamics of threads and footpoints}",
JOURNAL=aap,
YEAR=1991,
MONTH=dec,
VOLUME=252,
PAGES={353-365},
ADSURL={http://adsabs.harvard.edu/abs/1991A%26A...252..353S}
}

@ARTICLE{SenS+Mangalam2018,
AUTHOR={{Sen}, S. and {Mangalam}, A.},
TITLE="{Model of a fluxtube with a twisted magnetic field in the stratified solar
atmosphere}",
JOURNAL={Advances in Space Research},
YEAR=2018,
MONTH=jan,
VOLUME={61},
NUMBER={2},
PAGES={617-627},
DOI={10.1016/j.asr.2017.05.032},
ARCHIVEPREFIX={arXiv},
EPRINT={1705.08100},
PRIMARYCLASS={astro-ph.SR},
ADSURL={https://ui.adsabs.harvard.edu/abs/2018AdSpR..61..617S}
}

@ARTICLE{Shafranov1958,
AUTHOR={{Shafranov}, V.~D.},
TITLE="{On Magnetohydrodynamical Equilibrium Configurations}",
JOURNAL={Soviet Journal of Experimental and Theoretical Physics},
YEAR=1958,
VOLUME=6,
PAGES={545-554},
ADSURL={http://adsabs.harvard.edu/abs/1958JETP....6..545S}
}

@ARTICLE{Shafranov1966,
AUTHOR={{Shafranov}, V.~D.},
TITLE="{Plasma Equilibrium in a Magnetic Field}",
JOURNAL={Reviews of Plasma Physics },
YEAR=1966,
VOLUME=2,
PAGES={103-150},
ADSURL={http://adsabs.harvard.edu/abs/1966RvPP....2..103S}
}

@BOOK{ThomasJH+WeissNO2008,
AUTHOR={{Thomas}, J.~H. and {Weiss}, N.~O.},
TITLE="{Sunspots and Starspots}",
BOOKTITLE={Sustainability},
YEAR=2008,
MONTH=oct,
PUBLISHER={Cambridge University Press},
ADSURL={http://adsabs.harvard.edu/abs/2008sust.book.....T}
}

@ARTICLE{van_Ballegooijen+Martens1990,
AUTHOR={{van Ballegooijen}, A.~A. and {Martens}, P.~C.~H.},
TITLE="{Magnetic fields in quiescent prominences}",
JOURNAL=apj,
YEAR=1990,
MONTH=sep,
VOLUME=361,
PAGES={283-289},
DOI={10.1086/169193},
ADSURL={http://adsabs.harvard.edu/abs/1990ApJ...361..283V}
}

@ARTICLE{WilsonPR1977,
AUTHOR={{Wilson}, P.~R.},
TITLE="{The Elementary Theory of Twisted Flux Tubes. I. Equilibrium Configurations.}",
JOURNAL=apj,
YEAR=1977,
MONTH=jun,
VOLUME={214},
PAGES={611-615},
DOI={10.1086/155286},
ADSURL={https://ui.adsabs.harvard.edu/abs/1977ApJ...214..611W}
}

@BOOK{Wolfram2003,
AUTHOR={{Wolfram}, S.},
TITLE="{Mathematica: A System for Doing Mathematics by Computer, 5th Edition}",
BOOKTITLE={Mathematica: a system for doing mathematics by computer, 5th edition},
PUBLISHER={Wolfram Media and Cambridge University Press},
YEAR=2003,
ADSURL={http://adsabs.harvard.edu/abs/1991msdm.book.....W}
}

@ARTICLE{Zirker+Engvold+Martin1998,
AUTHOR={{Zirker}, J.~B. and {Engvold}, O. and {Martin}, S.~F.},
TITLE="{Counter-streaming gas flows in solar prominences as evidence for vertical magnetic
fields}",
JOURNAL=nat,
YEAR=1998,
MONTH=dec,
VOLUME=396,
PAGES={440-441},
DOI={10.1038/24798},
ADSURL={http://adsabs.harvard.edu/abs/1998Natur.396..440Z}
}

@ARTICLE{Zweibel+Hundhausen1982,
AUTHOR={{Zweibel}, E.~G. and {Hundhausen}, A.~J.},
TITLE="{Magnetostatic Atmospheres - A family of Isothermal Solutions}",
JOURNAL=solphys,
YEAR=1982,
MONTH=mar,
VOLUME=76,
PAGES={261-299},
DOI={10.1007/BF00170987},
ADSURL={http://adsabs.harvard.edu/abs/1982SoPh...76..261Z}
}
\end{document}